\documentclass[journal]{IEEEtran} % 不要用 lettersize

\usepackage{amsmath, amsfonts, amssymb, mathtools}
\usepackage{graphicx}
\usepackage{array}
\usepackage{textcomp}
\usepackage{stfloats}
\usepackage{url}
\usepackage{booktabs}
\usepackage{verbatim}
\usepackage{float}
\usepackage{color}
\usepackage{cite}
\usepackage{amsmath}
\usepackage{algorithm}
\usepackage{algpseudocode}
\usepackage{mathrsfs}
\usepackage{caption}
\usepackage{xcolor}
\definecolor{myblue}{RGB}{0,90,180}
\definecolor{mygreen}{RGB}{0,130,0}

\usepackage[font=footnotesize]{caption}
\bstctlcite{IEEEexample:BSTcontrol}
\usepackage{subcaption}
\usepackage{caption}
\usepackage{hyperref}
\hypersetup{
	colorlinks=true,
	citecolor=blue,
	linkcolor=blue,
	urlcolor=blue
}
\makeatletter
\renewcommand*{\eqref}[1]{%
	\hyperref[{#1}]{\textup{\tagform@{\ref*{#1}}}}%
}
\makeatother
\usepackage[table]{xcolor}
\usepackage{array}
\definecolor{tablelavender}{RGB}{228,228,255}

\newcolumntype{C}[1]{>{\centering\arraybackslash}m{#1}}

\usepackage{subcaption}
\begin{document}
	
	\title{Seeing the Channel Beyond Position: Attitude-Aware Large Multimodal Model-{Assisted} Channel Estimation for UAV  Communications}
	
	\author{Jiayang Wan, 
	Yafei Wang,    
Jiawei Zhuang,  
Zheng Lin,
    Wenjin Wang, \IEEEmembership{ 
			Member, IEEE},  
            \\
            Shi Jin, \IEEEmembership{Fellow, IEEE},
		% <-this % stops a space 
	Tony Q. S. Quek, \IEEEmembership{Fellow, IEEE}

	 \thanks{
		Jiayang Wan, Yafei Wang, Jiawei Zhuang and Wenjin Wang are with the National Mobile Communications Research
		Laboratory, Southeast University, Nanjing 210096, China, and also
		with Purple Mountain Laboratories, Nanjing 211100, China (e-mail:
		\{jywan, wangyf, jwzhuang, wangwj\}@seu.edu.cn).} 
	 \thanks{
        Z. Lin is with the Interdisciplinary Centre for Security, Reliability and Trust (SnT), University of Luxembourg, L-1855 Luxembourg, Luxembourg (e-mail: zhenglin@ieee.org).} 
    	 \thanks{
       S. Jin is with the National Mobile Communications Research
Laboratory, Southeast University, Nanjing 210096, China (e-mail: {
jinshi}@seu.edu.cn).}   

	      \thanks{
      	Tony Q. S. Quek is with the Information Systems Technology and Design Pillar, Singapore University of Technology and Design, Singapore 487372, and also with the Yonsei Frontier Laboratory, Yonsei University, Seoul 03722, South Korea (e-mail: tonyquek@sutd.edu.sg).} 	
	}

	\markboth{}{}

	\maketitle
	
	\begin{abstract}

%随着低空经济的快速发展，精确信道估计对于保障无人机（UAV）与地面基站（BS）之间的可靠通信日益重要。然而，无人机的三维移动会改变反射路径与遮挡状态，而导频观测难以直接揭示传播路径与环境物体之间的对应关系，增加了动态低空环境中的信道估计难度。为应对这一挑战，本文提出一种面向低空通信的姿态感知大型多模态模型（LMM）辅助信道估计框架（AA-LMM-CE），联合利用视觉感知数据、惯性测量单元（IMU）测量与导频观测，获取传播环境的信道上下文信息。

%具体而言，本文采用由无人机位置、散射体索引和反射点位置组成的视觉信道参数（VCP）作为中间表示。在导频粗估的几何信道参数（GCP）基础上，设计融入环境信息、适配低空传播场景的提示词，引导 LMM 完成散射体分类与反射点回归。随后，根据预测的 VCP 重新计算路径角度和时延，细化初始传播几何。

%在此基础上，准确构建阵列响应还需要可靠的无人机姿态信息。因此，本文提出导频辅助的姿态感知信道重构（AA-CR）模块，以应对 IMU 测量噪声与传感器偏置可能引起的姿态估计误差。具体地，该模块利用导频一致性特征引导轻量化网络校正姿态，并基于校正后的阵列响应，结合路径增益先验估计路径复增益，从而提高信道重构精度。

%仿真结果表明，所提框架在有限导频观测下实现了较高的信道估计精度，并在不同散射体布局和天线配置下表现出适应性与鲁棒性。

\color{black}
Accurate channel estimation plays a crucial role in rapidly
evolving  low-altitude communications, in which three-dimensional
uncrewed aerial vehicle (UAV) mobility alters propagation geometry and conventional
pilot measurements cannot directly reveal environmental
interactions such as reflection and blockage.
\color{black}
To address these challenges, we propose an attitude-aware large multimodal model (LMM)-assisted channel estimation framework (AA-LMM-CE) for low-altitude communications, which jointly exploits visual sensing data, inertial measurement unit (IMU) measurements, and pilot observations to capture contextual channel information about the propagation environment.
Specifically, we begin by adopting visual channel parameters (VCPs), comprising UAV positions, scatterer indices, and reflection-point locations, as an intermediate representation. 
Building on coarse pilot-based estimates of geometric channel parameters (GCPs),
\color{black}
we design customized prompts
for low-altitude propagation that incorporate environmental
information to guide the LMM in learning propagation
geometry from visual sensing data.
\color{black}
The predicted VCPs are then used to recompute path angles and delays, refining the initial propagation geometry.
\color{black}
Building on the refined propagation geometry, we propose
a pilot-assisted attitude-aware channel reconstruction
(AA-CR) module to address potential attitude estimation
errors caused by IMU measurement noise and sensor biases.
The module integrates lightweight network-based attitude
correction with complex path gain estimation, using pilot
observations to refine coarse IMU attitude estimates and
construct corrected array responses. This design mitigates
attitude-induced array response mismatch and improves the
accuracy of full space-frequency domain channel reconstruction.
\color{black}
Simulation results demonstrate that the proposed framework achieves high channel estimation accuracy with limited pilot observations and exhibits adaptability and robustness across different scatterer layouts and antenna configurations.
    \end{abstract}

\color{black} 


\vspace{-2mm}

\section{Introduction}\label{Introduction}

%随着无人机（UAV）在巡检、物流和应急通信等领域的广泛应用，可靠的低空无线连接已成为支撑空地协同业务的重要基础，而准确的信道估计是实现可靠传输的关键。低空无人机与地面基站（BS）之间的传播不仅包含视距（LoS）路径，还受到地面、建筑物立面及屋顶等环境表面的反射与遮挡影响。无人机的水平移动和高度变化会改变收发端与散射表面之间的相对几何关系，进而改变有效传播路径的组成、方向和时延。这些与环境结构密切相关的传播变化，使低空信道呈现复杂的空间变化特性，增加了准确估计信道的难度。

\vspace{-1mm}

\IEEEPARstart{W}{ith} the widespread use of uncrewed aerial vehicles (UAVs) in inspection, logistics, and emergency communications  \cite{wan2026qos,wan2026ckm}, reliable low-altitude wireless connectivity has become essential for air-ground collaborative services, with accurate channel estimation playing a key role in reliable transmission. 
Propagation between low-altitude UAVs and ground base stations (BSs) involves not only line-of-sight (LoS) paths but also reflections and blockages associated with environmental surfaces such as the ground, building facades, and rooftops. 
Furthermore, UAV horizontal motion and altitude changes alter the relative geometry between the transceivers and scattering surfaces, thereby changing the set of effective propagation paths and their associated directions and delays\cite{huang2021empirical}.
These environment-dependent propagation variations give rise to complex spatial channel characteristics  and pose challenges to accurate channel estimation.

The variations in propagation geometry described above are primarily governed by UAV position, whereas the onboard array response to each path also depends on UAV attitude \cite{mielke2023application}.
For an array-equipped UAV, body rotation changes the propagation directions expressed in the local array coordinate system, thereby altering the relative phases across antenna elements and the directional antenna gains.
In practical systems, UAV attitude is typically estimated using an onboard inertial measurement unit (IMU), but sensor noise and biases introduce estimation errors that cause array response mismatch and make full channel recovery more challenging \cite{Wang2022Jittering}.
Therefore, low-altitude channel estimation requires joint consideration of environmental propagation geometry and the influence of UAV attitude on array responses to improve full channel reconstruction accuracy.

\vspace{-2mm}

\subsection{Related Work}

%传统信道估计通常采用最小二乘（LS）和线性最小均方误差（LMMSE）等方法，根据导频观测估计信道矩阵 \cite{zhuang2026dmrs,zhu2024joint}。当阵列规模较小时，这类方法能够以较低的训练开销获得有效的信道估计。然而，在采用大规模天线阵列的毫米波或亚太赫兹系统中，直接估计高维信道通常需要较多导频资源，其开销随待估计信道维度增大而增加。为降低估计维度，参数化信道估计方法利用高频信道的稀疏传播特性，通过估计路径角度、时延和复增益等几何信道参数（GCP），重构完整信道。由于主要传播路径数量通常有限，这类方法能够减少待估计参数，并降低所需的导频开销。然而，随着无人机移动，路径的出现、消失及主导散射体的切换可能引起 GCP 突变，使其随位置呈现分段连续变化，增加跨位置预测的难度。因此，需要进一步引入传播环境的几何与遮挡信息，关联无人机位置、环境物体与传播路径，为学习位置到信道的映射提供物理依据。

\color{black}
Conventional channel estimation typically employs methods
such as least squares (LS) and linear minimum mean-square
error (LMMSE) estimation to recover the channel matrix
from pilot observations \cite{zhuang2026dmrs,zhu2024joint}.
For small antenna arrays, these methods can provide
effective channel estimates with modest pilot overhead.
However, in millimeter-wave or sub-terahertz (sub-THz) systems
with large antenna arrays, direct estimation of
high-dimensional channels typically requires substantial
pilot resources, with the overhead increasing with
the channel dimension \cite{zhou2025lowoverhead}.
To reduce the estimation dimensionality, parametric methods
exploit the sparse propagation structure of high-frequency
channels and reconstruct the full channel by estimating
geometric channel parameters (GCPs), including path angles,
delays, and complex gains \cite{venugopal2017channel,liao2019closed}.
Since the number of dominant propagation paths is
typically limited, these methods reduce the number of
parameters to be estimated and the required pilot overhead \cite{liao2019closed}.
However, when GCPs are further used to establish
a location-to-channel mapping, path appearance and
disappearance, together with changes in dominant scatterers
caused by UAV mobility, may induce abrupt parameter
variations, complicating channel prediction across locations \cite{bai2022nonstationary}.
These limitations motivate further investigation into
exploiting spatial channel regularities and environmental
information for channel estimation with limited pilot
resources.

%近年来，利用信道知识地图（CKM）辅助信道估计受到广泛关注。此类方法通过学习信道的空间分布，根据无人机位置推断相应的信道信息，从而减少对实时导频测量的依赖，降低信道获取开销 \cite{zeng2024tutorial,wan2026scheduling,wan2026toward}。具体而言，文献 \cite{wu2024environment} 将 CKM 提供的准静态信道信息与动态物体位置的实时感知相结合，实现动态环境下的低开销信道估计。然而，直接学习无人机位置到高维信道状态信息（CSI）的端到端映射，通常需要大量覆盖目标区域的训练样本，以充分刻画信道的空间变化。另一类研究利用数字孪生（Digital Twin，DT）建立物理环境的数字化表示，将传播环境信息引入信道映射。此类方法通过建模场景几何与材料属性，并利用射线追踪计算传播路径，预测不同无人机位置对应的信道信息 \cite{ding2022digital,khan2022digital}。

In recent years, channel knowledge map (CKM)-assisted channel estimation
has attracted considerable attention \cite{zeng2024tutorial,wu2024environment}.
By learning the spatial distribution of channel
characteristics, these methods infer channel information
from the user's position, reducing reliance on real-time
pilot measurements and lowering channel acquisition
overhead
\cite{wan2026scheduling,wan2026toward}.
Specifically, \cite{wu2024environment} combines
quasi-static channel information provided by a CKM
with real-time sensing of dynamic object locations
to enable low-overhead channel estimation in
dynamic environments.
However, directly learning an end-to-end mapping
from UAV position to high-dimensional channel state information (CSI)  typically
requires extensive training samples covering the
target region to adequately capture spatial
channel variations.
Another line of research employs digital twins (DTs)
to construct digital representations of the physical
environment, incorporating propagation environment
information into channel mapping \cite{ding2022digital,khan2022digital}.
These methods model scene geometry and material
properties and use ray tracing to compute propagation
paths, thereby predicting channel information at
different UAV positions
\cite{ding2022digital}.
However, the accuracy of these methods depends on the fidelity of the environmental model, whose construction and calibration require high-quality scene data, while data-driven approaches additionally require sufficient training samples and model updates \cite{khan2022digital}. Consequently, the sampling requirements for three-dimensional low-altitude environments and the overhead of maintaining models in dynamic environments limit their applicability when data are scarce.

Recent advances in multimodal sensing, including visual and depth sensing, have opened new avenues for identifying propagation paths and their associations with environmental objects \cite{zhuang2026olam,cui2024survey,kim2026large111,kim2026large,jeong2026large}.
Red-green-blue-depth (RGB-D) data capture both object appearance and spatial structure, while large multimodal models (LMMs) jointly process images and textual information to extract semantic and geometric features relevant to channel propagation \cite{zhuang2026olam,cui2024survey}.
Building on these capabilities, existing studies  \cite{kim2026large,kim2026large111} on terrestrial multiple-input single-output (MISO) communication systems have introduced visual channel parameters (VCPs), which characterize propagation geometry through user positions, scatterer indices, and reflection-point locations, linking environmental sensing with channel modeling.
Compared with directly learning a mapping from location to high-dimensional CSI, this intermediate representation explicitly associates environmental objects with propagation paths, providing a basis for incorporating physical structure into channel prediction \cite{jeong2026large}.
However, in low-altitude communications, changes in UAV horizontal position and altitude alter reflection paths and blockage conditions, complicating propagation geometry prediction. Meanwhile, UAV attitude variations affect antenna-element phases and directional gains, giving rise to different array channels at the same location.
Even with known propagation geometry, directly using noisy IMU attitude estimates may introduce array response mismatch \cite{Wang2022Jittering}.
Therefore, accurately inferring the set of propagation paths in complex low-altitude environments from multimodal information and integrating reliable attitude estimates for full array channel reconstruction remain open research challenges.

\color{black}

\vspace{-2mm}

\subsection{Motivation and Main Contributions}\label{Motivation and Main Contributions}

\color{black}

The above studies indicate that conventional channel estimation is constrained by pilot overhead in systems with large antenna arrays and does not readily establish explicit associations between propagation paths and environmental objects.
Existing LMM-assisted methods incorporate visual observations and textual descriptions and use VCPs as an intermediate representation for scatterer identification and reflection-point prediction, enhancing environmental understanding and propagation geometry inference.
However, extending these methods to low-altitude  UAV communications presents two challenges.
On the one hand, three-dimensional UAV mobility alters effective reflecting surfaces and blockage conditions, necessitating the incorporation of low-altitude environmental information into propagation path prediction.
On the other hand, UAV attitude variations affect antenna-element phases and directional gains of the onboard array, making propagation geometry alone insufficient to determine the full space-frequency domain channel. Moreover, noisy attitude estimates obtained from an IMU may introduce array response mismatch.
Therefore, an LMM-assisted channel estimation framework is needed for low-altitude UAV communications to enable full array channel reconstruction from limited pilot observations.

Motivated by the above challenges, the main contributions
of this work are summarized as follows:
\begin{itemize}
    %.为在有限导频条件下重构低空 UAV 完整阵列信道，本文提出姿态感知 LMM 辅助信道估计框架（AA-LMM-CE）。该框架利用 LMM 学习 UAV 位置与环境物体、有效散射体及反射点之间的关系，为信道估计引入环境几何约束，补充有限导频中的传播结构信息。针对 UAV 的三维移动与姿态变化，框架结合低空环境信息预测传播几何，并通过姿态相关阵列建模与导频辅助姿态校正，刻画机体旋转引起的阵元相位和方向增益变化，实现完整频域信道重构。
    \item To reconstruct the full space-frequency domain channel in low-altitude  communications from limited pilot observations, we propose an attitude-aware LMM-assisted channel estimation framework (AA-LMM-CE).    
The framework incorporates RGB-D  observations and uses the LMM to learn the relationships between three-dimensional UAV positions, scatterer indices, and reflection-point locations, providing propagation geometry constraints for channel recovery.
Furthermore, the framework constructs array responses from coarse IMU attitude estimates and reconstructs the full frequency-domain channel through pilot-assisted attitude correction and complex path gain estimation.

    %针对 UAV 三维移动引起的有效反射表面与遮挡关系变化，本文设计适配低空传播场景的 LMM 几何学习方法。在导频粗估的 GCP 基础上，将低空环境信息与三维空间关系融入任务提示，引导 LMM 结合视觉观测完成散射体分类和反射点回归。随后，根据预测的 VCP 重新计算路径角度与时延，以环境几何信息细化导频粗估结果，为后续阵列响应构建提供依据。
    \item To account for changes in effective reflecting surfaces and blockage conditions induced by three-dimensional UAV mobility, we develop an LMM-based geometry learning method tailored to low-altitude propagation scenarios.
    Building on coarse pilot-based GCP estimates, we incorporate low-altitude environmental information and three-dimensional spatial relationships into task-specific prompts to guide the LMM in scatterer classification and reflection-point regression based on visual observations.
The predicted VCPs are then used to recompute path angles and delays, refining the coarse pilot-based estimates with environmental geometry and providing a basis for subsequent array response construction.

%针对 IMU 测量噪声与传感器偏置可能引起的阵列响应失配，本文提出导频辅助的姿态感知信道重构（AA-CR）模块。在预测传播几何的基础上，该模块提取候选姿态对应的导频一致性特征，引导轻量化网络对粗略 IMU 姿态进行连续校正，并据此更新阵元相位与天线方向增益。进一步，结合校正后的阵列响应与训练数据构建的路径增益先验，估计路径复增益，减轻姿态不确定性对完整信道重构的影响。
    \item To mitigate array response mismatch arising from IMU measurement noise and sensor biases, we propose a pilot-assisted attitude-aware channel reconstruction (AA-CR) module.
    Given the predicted propagation geometry, the module extracts pilot-consistency features evaluated at candidate attitudes to guide a lightweight network in predicting continuous-valued corrections to coarse IMU attitude estimates, with the antenna-element phases and directional gains updated accordingly.
The corrected array responses are then combined with a path-gain prior derived from training data to estimate complex path gains, mitigating the impact of attitude uncertainty on full channel reconstruction.

    %仿真结果表明，the proposed framework achieves high channel estimation accuracy with limited pilot observations and exhibits adaptability and robustness across different scatterer layouts and antenna configurations.
   \item Simulation results demonstrate that the proposed framework achieves high channel estimation accuracy with limited pilot observations and exhibits adaptability and robustness across different scatterer layouts and antenna configurations.

\end{itemize}

\color{black}

\begin{figure*}[t]
  \centering
  \includegraphics[width=0.85\textwidth]{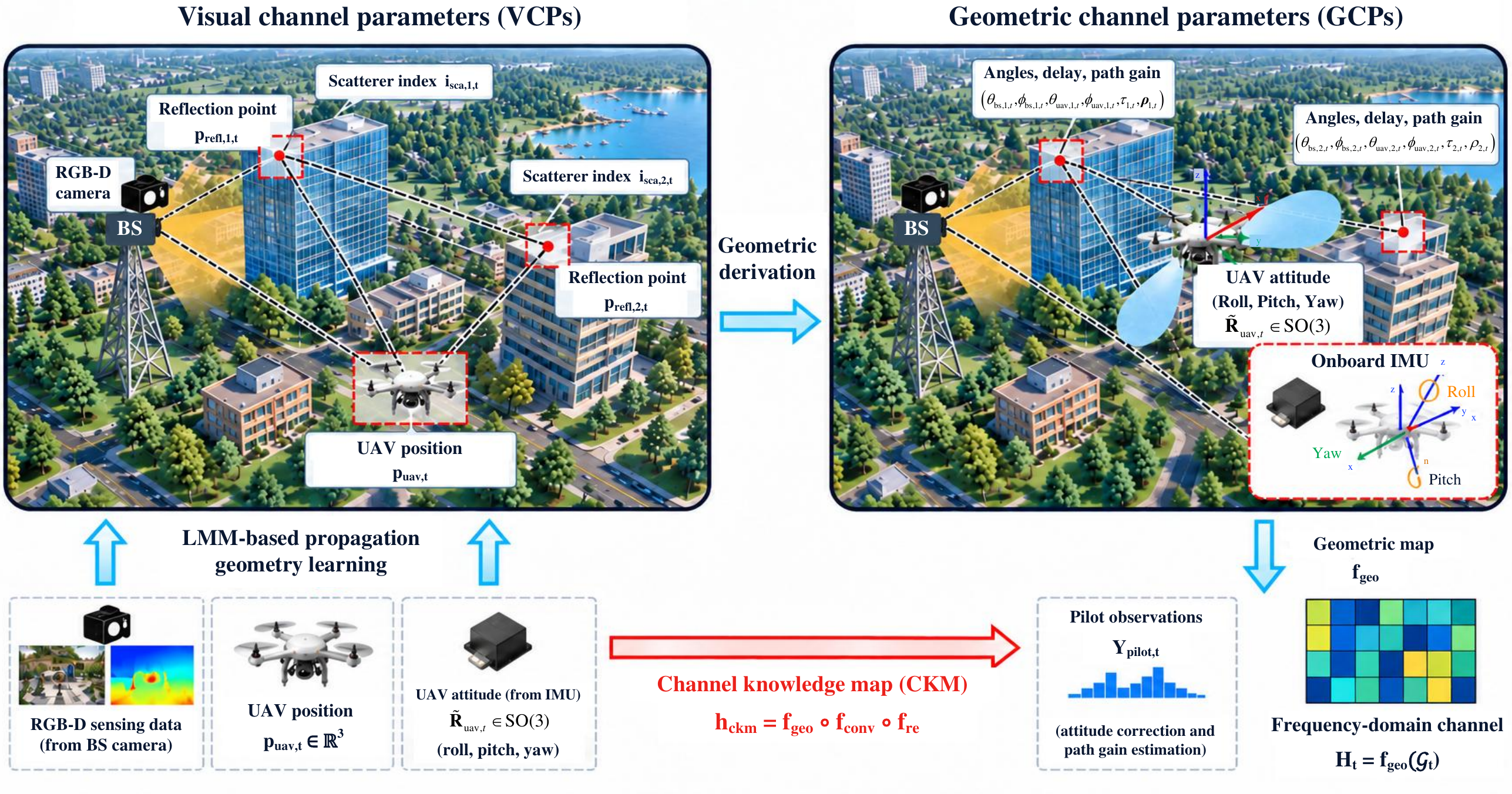}
\caption{Illustration of a multimodal-assisted mapping from UAV pose (position and attitude) to the frequency-domain channel matrix in low-altitude communications. The mapping $h_{\mathrm{ckm}}$ comprises the reflection mapping $f_{\mathrm{re}}$, the conversion mapping $f_{\mathrm{conv}}$, and the attitude-aware geometric mapping $f_{\mathrm{geo}}$, with UAV attitude provided by the onboard IMU.}
  \label{fig111111}
\end{figure*}

The remainder of this paper is organized as follows.
Section~\ref{System Model} introduces the multimodal-{assisted}
low-altitude communication system model and formulates the
{channel estimation} problem.
Section~\ref{Proposed Attitude-Aware LMM-Aided Channel Estimation}
presents the proposed AA-LMM-CE framework.
Section~\ref{5} presents the simulation results,
and Section~\ref{Conclusion} concludes the paper.

\textit{Notations:}
Bold lowercase and uppercase letters denote vectors and
matrices or tensors, respectively.
The operators $(\cdot)^T$, $(\cdot)^*$, and
$(\cdot)^H$ denote the transpose, complex
conjugate, and conjugate transpose, respectively.
The norms $\|\cdot\|_2$ and $\|\cdot\|_{\mathrm F}$
denote the Euclidean and Frobenius norms, respectively.
The sets of real and complex numbers are denoted by
$\mathbb R$ and $\mathbb C$, respectively, and
$\mathbf I_n$ denotes the $n\times n$ identity matrix.

\vspace{-2mm}

%系统模型
\section{System Model and Problem Formulation}\label{System Model}

%本节首先介绍多模态辅助的低空通信信号模型，随后描述所采用的多模态信息，并在此基础上建立适用于低空场景的几何空地（A2G）信道模型。
In this section, we first introduce the multimodal-assisted
low-altitude communication signal model
in Section~\ref{Multimodal-assisted Signal Model},
then develop a geometric air-to-ground (A2G) channel model
for low-altitude scenarios
in Section~\ref{sec:geometric-a2g-channel},
and finally formulate the low-altitude channel estimation
problem in Section~\ref{sec:problem-formulation}.

\vspace{-2mm}

%多模态辅助的系统信号模型
\subsection{Multimodal-Assisted Low-Altitude Signal Model}
\label{Multimodal-assisted Signal Model}

%本文考虑一个低空毫米波多输入多输出（MIMO）系统，其中，基站（BS）配备由 \(N_{\mathrm{bs}}=N_hN_v\) 根天线组成的均匀平面阵列（UPA），为一架配备 \(N_{\mathrm{uav}}=N_{h1}N_{v1}\) 根天线 UPA 的无人机（UAV）提供通信服务。\(N_h\) 和 \(N_v\) 分别表示基站阵列水平与垂直方向的阵元数，\(N_{h1}\) 和 \(N_{v1}\) 为无人机阵列对应的阵元数。基站部署多台 RGB-D 相机，用于感知周围的传播环境。无人机搭载惯性测量单元（IMU），通过角速度和加速度测量获得时刻 \(t\) 的姿态估计 \(\widetilde{\mathbf R}_{\mathrm{uav},t}\in\mathrm{SO}(3)\)。系统采用正交频分复用（OFDM），包含 \(S\) 个子载波，载波频率为 \(f_c\)，系统带宽为 \(B\)。第 \(s\) 个子载波的频率为 \(f_s=f_c+(s-S/2)\Delta f\)，其中，\(s=0,1,\ldots,S-1\)，\(\Delta f\triangleq B/S\) 为子载波间隔。

We consider a low-altitude millimeter-wave
multiple-input multiple-output (MIMO) system in Fig.~\ref{fig111111}, where
a BS equipped with a uniform planar
array (UPA) of $N_{\mathrm{bs}}=N_hN_v$
antennas serves a UAV
equipped with a UPA of
$N_{\mathrm{uav}}=N_{h1}N_{v1}$ antennas \cite{wang2026statistical,wang2026multi}.
$N_h$ and $N_v$ denote the numbers of antenna
elements along the horizontal and vertical dimensions
of the BS array, respectively, while $N_{h1}$ and
$N_{v1}$ denote the corresponding numbers for the UAV array.
%系统采用正交频分复用（OFDM），包含 \(S\) 个子载波，载波频率为 \(f_c\)，系统带宽为 \(B\)。第 \(s\) 个子载波的频率为 \(f_s=f_c+(s-S/2)\Delta f\)，其中，\(s=0,1,\ldots,S-1\)，\(\Delta f\triangleq B/S\) 为子载波间隔。
The system employs orthogonal frequency-division
multiplexing (OFDM) with $S$ subcarriers, carrier
frequency $f_c$, and bandwidth $B$.
The frequency of subcarrier $s$ is
$f_s\!=\!f_c\!+\!(s\!-\!S/2)\Delta f$,
$s\!=\!0,1,\ldots,S\!-\!1$, where
$\Delta f\!\triangleq\!B/S$ is the subcarrier spacing.

%本文采用全局坐标系（GCS）。基站位置与时刻 \(t\) 的无人机位置分别记为 \(\mathbf p_{\mathrm{bs}}\in\mathbb R^3\) 和 \(\mathbf p_{\mathrm{uav},t}\in\mathbb R^3\)。基站第 \(n\) 根天线的位置为 \(\mathbf p_{\mathrm{bs},n}\in\mathbb R^3\)，以第一根天线作为基站位置参考点，即 \(\mathbf p_{\mathrm{bs}}=\mathbf p_{\mathrm{bs},1}\)。基站阵列朝向由方位角 \(\alpha\)、下倾角 \(\beta\) 和倾斜角 \(\gamma\) 描述，分别对应绕 \(z\)、\(y\) 和 \(x\) 轴的旋转。
We adopt a global coordinate system (GCS).
The BS position and the UAV position at time $t$
are denoted by
$\mathbf p_{\mathrm{bs}}\in\mathbb R^3$ and
$\mathbf p_{\mathrm{uav},t}\in\mathbb R^3$,
respectively.
The position of the $n$-th BS antenna is
$\mathbf p_{\mathrm{bs},n}\in\mathbb R^3$,
with the first antenna serving as the BS position
reference, i.e.,
$\mathbf p_{\mathrm{bs}}=\mathbf p_{\mathrm{bs},1}$.
%基站阵列朝向由方位角 \(\alpha\)、下倾角 \(\beta\) 和倾斜角 \(\gamma\) 描述，分别对应绕 \(z\)、\(y\) 和 \(x\) 轴的旋转。
The BS array orientation is specified by the
bearing angle $\alpha$, downtilt angle $\beta$,
and slant angle $\gamma$, corresponding to rotations
about the $z$-, $y$-, and $x$-axes, respectively.
%系统采用时分双工（TDD）模式，并假设基站已知无人机位置 \(\mathbf p_{\mathrm{uav},t}\)。无人机发送上行导频信号，例如探测参考信号（SRS）；基站联合利用接收导频、RGB-D 图像、及其上报的 IMU 姿态估计，完成上行信道估计。
The system operates in time-division duplexing (TDD)
mode, and the UAV position
$\mathbf p_{\mathrm{uav},t}$ is assumed known to the BS.
The UAV transmits uplink pilots, such as
sounding reference signals (SRSs) \cite{zhu2024joint}, and the BS
estimates the uplink channel by exploiting
the received pilots, RGB-D images, 
and IMU-based attitude estimates reported by the UAV.
%在收发射频链路经过校准的条件下，基站利用 TDD 信道互易性获得下行信道信息，用于下行数据传输。
With calibrated transmit and receive radio-frequency chains,
the BS exploits TDD channel reciprocity to obtain
downlink channel information for downlink 
transmission  \cite{kim2026large}.

\subsubsection{Uplink Signal Model}

%在上述系统配置下，考虑采样时刻 \(t\) 对应的上行导频测量过程。导频传输占用 \(M\) 个 OFDM 符号和 \(P\) 个导频子载波，其索引集合分别定义为 \(\mathcal M\triangleq\{1,2,\ldots,M\}\) 和 \(\mathcal S\triangleq\{s_1,s_2,\ldots,s_P\}\subseteq\{0,1,\ldots,S-1\}\)。假设无人机位姿与无线信道在这 \(M\) 个导频 OFDM 符号期间近似保持不变。在第 \(m\in\mathcal M\) 个 OFDM 符号期间，无人机在每个导频子载波 \(s\in\mathcal S\) 上传输导频符号 \(x_m[s]=\sqrt{P_{\mathrm{tx}}}\)，其中，\(P_{\mathrm{tx}}\) 表示无人机所有发射天线在每个导频子载波上的总发射功率。无人机采用单位范数发射波束形成向量 \(\boldsymbol v_{m,t}\in\mathbb C^{N_{\mathrm{uav}}}\)，满足 \(\|\boldsymbol v_{m,t}\|_2=1\)，且同一 OFDM 符号内的所有导频子载波共用该向量。因此，发射信号向量为 \(\boldsymbol x_{m,t}[s]=\boldsymbol v_{m,t}x_m[s]=\sqrt{P_{\mathrm{tx}}}\,\boldsymbol v_{m,t}\in\mathbb C^{N_{\mathrm{uav}}}\)。令 \(\mathbf G_t[s]\in\mathbb C^{N_{\mathrm{bs}}\times N_{\mathrm{uav}}}\) 表示时刻 \(t\) 在子载波 \(s\) 上的完整上行信道矩阵。根据前述经过校准的 TDD 信道互易性，有 \(\mathbf G_t[s]=\mathbf H_t^{T}[s]\)，其中，\(\mathbf H_t[s]\in\mathbb C^{N_{\mathrm{uav}}\times N_{\mathrm{bs}}}\) 为对应的下行信道矩阵。基站在第 \(m\) 个 OFDM 符号、子载波 \(s\) 上接收到的信号为

We consider
the uplink pilot measurement process at sampling instant $t$.
Pilot transmission spans $M$ OFDM symbols
and $P$ pilot subcarriers.
Let $\mathcal M\!\triangleq\!\{1,\!2,\!\ldots,\!M\}$ and $\mathcal S\!\triangleq\!\{s_1,\!s_2,\!\ldots,\!s_P\}\!\subseteq\!\{0,\!1,\!\ldots,\!S-1\}$ denote the
OFDM-symbol and pilot-subcarrier index sets, respectively.
The UAV pose and the wireless channel are assumed to remain
approximately constant over these $M$ pilot OFDM symbols \cite{kim2026large111}.
During OFDM symbol $m\in\mathcal M$, the UAV transmits
$x_m[s]=\sqrt{P_{\mathrm{tx}}}$ on each pilot subcarrier
$s\in\mathcal S$, where $P_{\mathrm{tx}}$ denotes the total
transmit power across all UAV antennas per pilot subcarrier.
The UAV employs a unit-norm transmit beamforming vector
$\boldsymbol{v}_{m,t}\!\in\!\mathbb C^{N_{\mathrm{uav}}}$
satisfying
$\lVert\boldsymbol{v}_{m,t}\rVert_2\!=\!1$.
This vector is shared across all pilot subcarriers within
the same OFDM symbol.
The transmitted signal vector is therefore
$
\boldsymbol{x}_{m,t}[s]
=\boldsymbol{v}_{m,t}x_m[s]
=\sqrt{P_{\mathrm{tx}}}\,\boldsymbol{v}_{m,t}
\in\mathbb C^{N_{\mathrm{uav}}}$.
Let $\mathbf G_t[s]\in
\mathbb C^{N_{\mathrm{bs}}\times N_{\mathrm{uav}}}$
denote the uplink channel matrix on subcarrier $s$
at sampling instant $t$.
Under the calibrated TDD reciprocity described above,
$\mathbf G_t[s]=\mathbf H_t^{T}[s]$,
where $\mathbf H_t[s]\in
\mathbb C^{N_{\mathrm{uav}}\times N_{\mathrm{bs}}}$
is the corresponding downlink channel matrix.
The signal received at the BS on subcarrier $s$ during
OFDM symbol $m$ is
\vspace{-2mm}
\begin{equation}
    \boldsymbol{r}_{m,t}[s]
    =
    \sqrt{P_{\mathrm{tx}}}\,
    \mathbf G_t[s]\boldsymbol{v}_{m,t}
    +
    \boldsymbol{n}_{m,t}[s],
\end{equation}
where $\boldsymbol{r}_{m,t}[s]\in\mathbb C^{N_{\mathrm{bs}}}$,
and the additive Gaussian noise satisfies
$\boldsymbol{n}_{m,t}[s]\sim
\mathcal{CN}(\boldsymbol{0}_{N_{\mathrm{bs}}},
\sigma_n^2\mathbf I_{N_{\mathrm{bs}}})$.
The effective frequency-domain channel associated with
the transmit beamforming vector $\boldsymbol{v}_{m,t}$
is defined as
$\mathbf{h}_{m,t}[s]\triangleq
\mathbf G_t[s]\boldsymbol{v}_{m,t}
\in\mathbb C^{N_{\mathrm{bs}}}$.
The BS processes the received signal using a receive
combining matrix $\mathbf W_{m,t}[s]\in
\mathbb C^{N_{\mathrm{bs}}\times N_{\mathrm c}}$,
where $N_{\mathrm c}$ denotes the dimension of the combined
observation.
The transmit beamforming vectors and receive combining
matrices used for pilot measurements are predetermined
and known to the BS.
The resulting signal
$\boldsymbol{y}_{m,t}[s]\in\mathbb C^{N_{\mathrm c}}$
is given by
\begin{equation}
    \boldsymbol{y}_{m,t}[s]
    \!=\!
    \mathbf W_{m,t}^{H}[s]\boldsymbol{r}_{m,t}[s]
    \!=\!
    \sqrt{P_{\mathrm{tx}}}\,
    \mathbf W_{m,t}^{H}[s]\mathbf{h}_{m,t}[s]
    +
    \boldsymbol{z}_{m,t}[s],
    \label{signal}
\end{equation}
where $\boldsymbol{z}_{m,t}[s]\!\triangleq\!\mathbf W_{m,t}^{H}[s]\boldsymbol{n}_{m,t}[s]\!\in\!\mathbb C^{N_{\mathrm c}}$
is the combined noise.
By vertically stacking the combined signals for all
$m\in\mathcal M$, we obtain the observation vector
$\boldsymbol{y}_t[s]\!\triangleq\![\boldsymbol{y}_{1,t}^{T}[s],\!\ldots,\!\boldsymbol{y}_{M,t}^{T}[s]]^{T}\!\in\!\mathbb C^{MN_{\mathrm c}}$
on subcarrier $s$.
Similarly, we define the stacked effective channel vector as
$\mathbf{h}_t[s]\!\triangleq\![\mathbf{h}_{1,t}^{T}[s],\!\ldots,\!\mathbf{h}_{M,t}^{T}[s]]^{T}\!\in\!\mathbb C^{MN_{\mathrm{bs}}}$.
The resulting observation model is
\vspace{-1mm}
\begin{equation}
    \boldsymbol{y}_t[s]
    =
    \sqrt{P_{\mathrm{tx}}}\,
    \mathbf W_t^{H}[s]\mathbf{h}_t[s]
    +
    \boldsymbol{z}_t[s],
\end{equation}
where $\mathbf W_t[s]\!\triangleq\!\operatorname{bdiag}\!(\mathbf W_{1,t}[s],\!\ldots,\!\mathbf W_{M,t}[s])\!\in\!\mathbb C^{MN_{\mathrm{bs}}\!\times\!MN_{\mathrm c}}$ is the block-diagonal receive combining matrix, $\operatorname{bdiag}(\cdot)$ denotes block-diagonal concatenation, and $\boldsymbol{z}_t[s]\!\triangleq\![\boldsymbol{z}_{1,t}^{T}[s],\!\ldots,\!\boldsymbol{z}_{M,t}^{T}[s]]^{T}\!\in\!\mathbb C^{MN_{\mathrm c}}$ is the stacked combined noise.
By arranging the observation vectors on all pilot
subcarriers $s\in\mathcal S$ as columns, we obtain
the pilot measurement matrix
$\mathbf Y_{\mathrm{pilot},t}\triangleq
[\boldsymbol{y}_t[s_1],\ldots,\boldsymbol{y}_t[s_P]]
\in\mathbb C^{MN_{\mathrm c}\times P}$.
Thus,
\vspace{-1mm}
\begin{equation}
    \begin{aligned}
        \mathbf Y_{\mathrm{pilot},t}
        &=
        \sqrt{P_{\mathrm{tx}}}
        \big[
        \mathbf W_t^{H}[s_1]\mathbf{h}_t[s_1],
        \ldots,
        \mathbf W_t^{H}[s_P]\mathbf{h}_t[s_P]
        \big]
        +\mathbf Z_t
        \\
        &=
        \sqrt{P_{\mathrm{tx}}}\,
        \mathbf W_{\mathcal S,t}^{H}
        \big(
        \mathbf I_P\odot\mathbf H_{\mathrm{eff},t}
        \big)
        +\mathbf Z_t,
    \end{aligned}
\end{equation}
where
$\mathbf H_{\mathrm{eff},t}\!\triangleq\![\boldsymbol h_t[s_1],\!\ldots,\!\boldsymbol h_t[s_P]]\!\in\!\mathbb C^{MN_{\mathrm{bs}}\!\times\!P}$
is the stacked effective channel matrix on the pilot
subcarriers,
$\mathbf W_{\mathcal S,t}\!\triangleq\!
\operatorname{col}_{p=1}^{P}\!\{\mathbf W_t[s_p]\}
\!\in\!\mathbb C^{PMN_{\mathrm{bs}}\times MN_{\mathrm c}}$,
and $\mathbf Z_t\!\triangleq\![\boldsymbol z_t[s_1],\!\ldots,\!\boldsymbol z_t[s_P]]\!\in\!\mathbb C^{MN_{\mathrm c}\!\times\!P}$.
$\operatorname{col}\{\cdot\}$ denotes vertical
concatenation and $\odot$ denotes the Khatri-Rao product.

\subsubsection{Multimodal Sensing Information}

%本文考虑一种多模态辅助的低空通信系统，其中，基站部署由 \(N_{\mathrm{cam}}\) 台 RGB-D 相机构成的环形相机阵列，每台相机覆盖一个特定的角度扇区。以 Intel RealSense L515 为例，其水平和垂直视场角分别约为 \(70^\circ\) 和 \(45^\circ\)。在理想覆盖条件下，覆盖水平 \(360^\circ\)、垂直 \(90^\circ\) 的目标区域需要 \(N_{\mathrm{cam}}=\lceil360^\circ/70^\circ\rceil\lceil90^\circ/45^\circ\rceil=12\) 台相机。RGB-D 图像采集与上行导频传输同步进行。

%本文考虑一种多模态辅助的低空通信系统，其中，基站部署由 \(N_{\mathrm{cam}}\) 台 RGB-D 相机构成的环形相机阵列，每台相机覆盖一个特定的角度扇区。
In this paper, we consider a multimodal-assisted low-altitude communication
system in which the BS deploys a circular array of
$N_{\mathrm{cam}}$ RGB-D cameras, each covering a specific
angular sector \cite{kim2026large111}.
%以 Intel RealSense L515 为例，其水平和垂直视场角分别约为 \(70^\circ\) 和 \(45^\circ\)。在理想覆盖条件下，覆盖水平 \(360^\circ\)、垂直 \(90^\circ\) 的目标区域需要 \(N_{\mathrm{cam}}=\lceil360^\circ/70^\circ\rceil\lceil90^\circ/45^\circ\rceil=12\) 台相机。RGB-D 图像采集与上行导频传输同步进行。
\color{black}
The BS is equipped with $N_{\mathrm{cam}}$ RGB-D cameras
arranged in two vertically stacked rings to observe the
surrounding propagation environment at different azimuth
and elevation angles. Each camera produces aligned RGB
and depth images, providing complementary appearance
and geometric information for identifying candidate
reflecting surfaces.
\color{black}
\color{black}
RGB-D images and uplink pilot observations are assumed to be temporally aligned using timestamps and to correspond to the same propagation geometry at time \(t\) \cite{kim2026large}.
\color{black}
%此外，无人机搭载 IMU，通过三轴陀螺仪和三轴加速度计分别测量角速度与加速度，并通过姿态估计算法获得含噪姿态估计 \(\widetilde{\mathbf R}_{\mathrm{uav},t}\in\mathrm{SO}(3)\)。姿态数据附带时间戳并传输至基站，以便与 RGB-D 图像和上行导频测量进行时间对齐。因此，时刻 \(t\) 的多模态感知信息定义为
Furthermore, the UAV carries an IMU that measures
angular velocity and acceleration using a tri-axial
gyroscope and a tri-axial accelerometer, respectively \cite{Wang2022Jittering}.
%通过姿态估计算法获得含噪姿态估计 \(\widetilde{\mathbf R}_{\mathrm{uav},t}\in\mathrm{SO}(3)\)。
An attitude estimation algorithm processes these
measurements to obtain the noisy attitude estimate
$\widetilde{\mathbf R}_{\mathrm{uav},t}\in\mathrm{SO}(3)$.
%姿态数据附带时间戳并传输至基站，以便与 RGB-D 图像和上行导频测量进行时间对齐。因此，时刻 \(t\) 的多模态感知信息定义为
The attitude data are timestamped and transmitted to
the BS for temporal alignment with the RGB-D images
and uplink pilot measurements \cite{furgale2013unified}.
Accordingly, the multimodal sensing information at
time $t$ is defined as
\vspace{-2mm}
\begin{equation}
    \mathcal D_{\mathrm{multi},t}
    \triangleq
    \left\{
        \left\{
            \mathbf I_{\mathrm{RGB},t}^{(c)},
            \mathbf D_{\mathrm{depth},t}^{(c)}
        \right\}_{c=1}^{N_{\mathrm{cam}}},
        \widetilde{\mathbf R}_{\mathrm{uav},t}
    \right\},
\end{equation}
where $\mathbf I_{\mathrm{RGB},t}^{(c)}$ and
$\mathbf D_{\mathrm{depth},t}^{(c)}$ denote the RGB image
captured by the $c$-th camera and its pixel-aligned
depth map, respectively.
These sensing data are aligned with the pilot
measurement matrix $\mathbf Y_{\mathrm{pilot},t}$
using timestamps.
The resulting joint observation at the BS is denoted by
$\mathcal O_t\triangleq
\{\mathbf Y_{\mathrm{pilot},t},\mathcal D_{\mathrm{multi},t}\}$.

\vspace{-2mm}

\subsection{Geometric A2G MIMO Channel Model}
\label{sec:geometric-a2g-channel}

%在本文中，我们采用包含 \(L\) 条路径的稀疏几何信道模型，其中，\(l=0\) 对应 LoS 路径，\(l=1,\ldots,L-1\) 对应单次反射 NLoS 路径。LoS 路径被遮挡时，其增益设为零。

We consider a sparse geometric channel model comprising
$L$ paths
\footnote{Given the sparse multipath nature of millimeter-wave channels \cite{poddar2024tutorial}, we retain at most five dominant propagation paths to capture the principal contributions to the channel response.}
, where $l=0$ denotes the LoS path and
$l=1,\ldots,L-1$ denote non-line-of-sight (NLoS) paths
\footnote{In this work, we consider only single-bounce reflected rays \cite{kim2026large111,kim2026large}; thus, each NLoS path is associated with a single scatterer.}.
The LoS path gain is set to zero when blocked.
%以无人机阵列参考点作为 \(\mathbf p_{\mathrm{uav},t}\) 的位置参考，令 \(\mathbf q_k\) 表示第 \(k\) 个阵元相对于该点的机体坐标，\(\mathbf R_{\mathrm{uav},t}\) 为从机体坐标系到全局坐标系的真实姿态旋转矩阵。
Taking the UAV array reference point as
$\mathbf p_{\mathrm{uav},t}$, let $\mathbf q_k$ denote
the position of the $k$-th antenna element relative
to this point in the UAV body frame.
The true attitude rotation matrix
$\mathbf R_{\mathrm{uav},t}$ maps vectors from
the body frame to the global coordinate system.
%基站阵元的相对位置为 \(\mathbf b_n\triangleq\mathbf p_{\mathrm{bs},n}-\mathbf p_{\mathrm{bs}}\)。路径方向 \(\mathbf u_{l,t}\) 和 \(\mathbf d_{l,t}\) 分别为从基站和无人机指向反射点的全局单位向量；对于 LoS 路径，两者分别指向无人机和基站。
The relative position of the $n$-th BS antenna is
$\mathbf b_n\triangleq
\mathbf p_{\mathrm{bs},n}-\mathbf p_{\mathrm{bs}}$.
For an NLoS path, $\mathbf u_{l,t}$ and $\mathbf d_{l,t}$
are global unit direction vectors pointing from
the BS and UAV toward the reflection point, respectively.
For the LoS path, they point toward the UAV and BS,
respectively.
%令 \(\nu_s\triangleq f_s-f_c\)、\(\kappa_s\triangleq2\pi f_s/c_0\)，其中 \(c_0\) 为光速。在远场平面波近似下，两端阵列响应的元素为
Let $\nu_s\triangleq f_s-f_c$ and
$\kappa_s\triangleq2\pi f_s/c_0$ denote the frequency
offset and wavenumber, respectively, where $c_0$
is the speed of light.
Under the far-field plane-wave approximation
\cite{wang2018spatial}, the BS receive array response is
\vspace{-2mm}
\begin{equation}
    \mathbf a_{\mathrm{bs},l,t}[s]
    =
    \left[
        e^{j\kappa_s\mathbf u_{l,t}^{T}\mathbf b_1},
        \ldots,
        e^{j\kappa_s\mathbf u_{l,t}^{T}
        \mathbf b_{N_{\mathrm{bs}}}}
    \right]^{T}.
\end{equation}
The corresponding attitude-dependent UAV transmit
array response is
\vspace{-2mm}
\begin{equation}
    \mathbf a_{\mathrm{uav},l,t}[s]
    =
    \left[
        e^{-j\kappa_s\mathbf d_{l,t}^{T}
        \mathbf R_{\mathrm{uav},t}\mathbf q_1},
        \ldots,
        e^{-j\kappa_s\mathbf d_{l,t}^{T}
        \mathbf R_{\mathrm{uav},t}\mathbf q_{N_{\mathrm{uav}}}}
    \right]^{T}.
\end{equation}

%假设同一阵列内的阵元具有相同的方向图与朝向，将两端阵元的方向增益归入场幅度因子 \(A_{l,t}\triangleq F_{\mathrm{bs}}(\mathbf u_{l,t})F_{\mathrm{uav}}(\mathbf R_{\mathrm{uav},t}^{T}\mathbf d_{l,t})\)。其中，\(F_{\mathrm{bs}}\) 已考虑基站固定朝向，\(F_{\mathrm{uav}}\) 定义于机体坐标系，两者均不包含波束形成增益。令路径时延为 \(\tau_{l,t}\)、传播距离为 \(d_{l,t}=c_0\tau_{l,t}\)，综合传播损耗、反射与分子吸收，复路径增益表示为
Assuming identical element patterns and orientations
within each array, we incorporate the directional
antenna gains into the field-amplitude factor
$A_{l,t}\triangleq
F_{\mathrm{bs}}(\mathbf u_{l,t})
F_{\mathrm{uav}}(
\mathbf R_{\mathrm{uav},t}^{T}\mathbf d_{l,t})$,
where $F_{\mathrm{bs}}$ accounts for the fixed BS
orientation, while $F_{\mathrm{uav}}$ is defined
in the UAV body frame; neither includes array
beamforming gains.
For path delay $\tau_{l,t}$ and propagation distance
$d_{l,t}=c_0\tau_{l,t}$, the complex path gain
accounting for propagation loss, reflection,
and molecular absorption is
\vspace{-1mm}
\begin{equation}
    \rho_{l,t}[s]
    =
    \frac{
        c_0A_{l,t}\Gamma_{l,t}(f_s)
    }{
        4\pi f_s d_{l,t}
    }
    e^{-\frac12k_{\mathrm{abs}}(f_s)d_{l,t}
    -j2\pi f_c\tau_{l,t}},
\end{equation}
where $k_{\mathrm{abs}}(f_s)$ is the molecular
absorption coefficient for power attenuation and
$\Gamma_{l,t}(f_s)$ is the reflection coefficient.
For NLoS paths, we adopt the perpendicular-polarization
Fresnel model for nonmagnetic media with a surface
roughness correction \cite{han2015multiray}
\vspace{-2mm}
\begin{equation}
    \Gamma_{l,t}(f_s)
    =
    \frac{
        \cos\psi_{l,t}
        -\sqrt{\eta_l^2-\sin^2\psi_{l,t}}
    }{
        \cos\psi_{l,t}
        +\sqrt{\eta_l^2-\sin^2\psi_{l,t}}
    }
    e^{-2(\kappa_s\sigma_l\cos\psi_{l,t})^2},
\end{equation}
where $\psi_{l,t}$ is the incidence angle measured
from the surface normal, $\sigma_l$ is the standard
deviation of the surface height, and $\eta_l=Z_0/Z_l$
is the ratio of the free-space impedance to the
material impedance.
For notational simplicity, the time dependence
of the material parameters through path-object
associations is omitted.
Residual effective polarization mismatch is absorbed
into the complex path gains to be estimated.
For an unobstructed LoS path, we set
$\Gamma_{0,t}(f_s)=1$ and
$d_{0,t}=\|\mathbf p_{\mathrm{bs}}
-\mathbf p_{\mathrm{uav},t}\|_2$.
Combining the path gains, propagation delays,
and array responses at both ends, the uplink
channel is expressed as
\vspace{-2mm}
\begin{equation}
    \mathbf G_t[s]
    =
    \sum_{l=0}^{L-1}
    \rho_{l,t}[s]e^{-j2\pi\nu_s\tau_{l,t}}
    \mathbf a_{\mathrm{bs},l,t}[s]
    \mathbf a_{\mathrm{uav},l,t}^{H}[s].
\end{equation}
The carrier-frequency propagation phase is included
in $\rho_{l,t}[s]$; hence, the separate delay factor
depends only on the frequency offset $\nu_s$.
By calibrated TDD reciprocity, the corresponding downlink
channel satisfies $\mathbf H_t[s]=\mathbf G_t^T[s]$.

\begin{figure*}[t]
    \centering
    \includegraphics[width=0.95\textwidth]{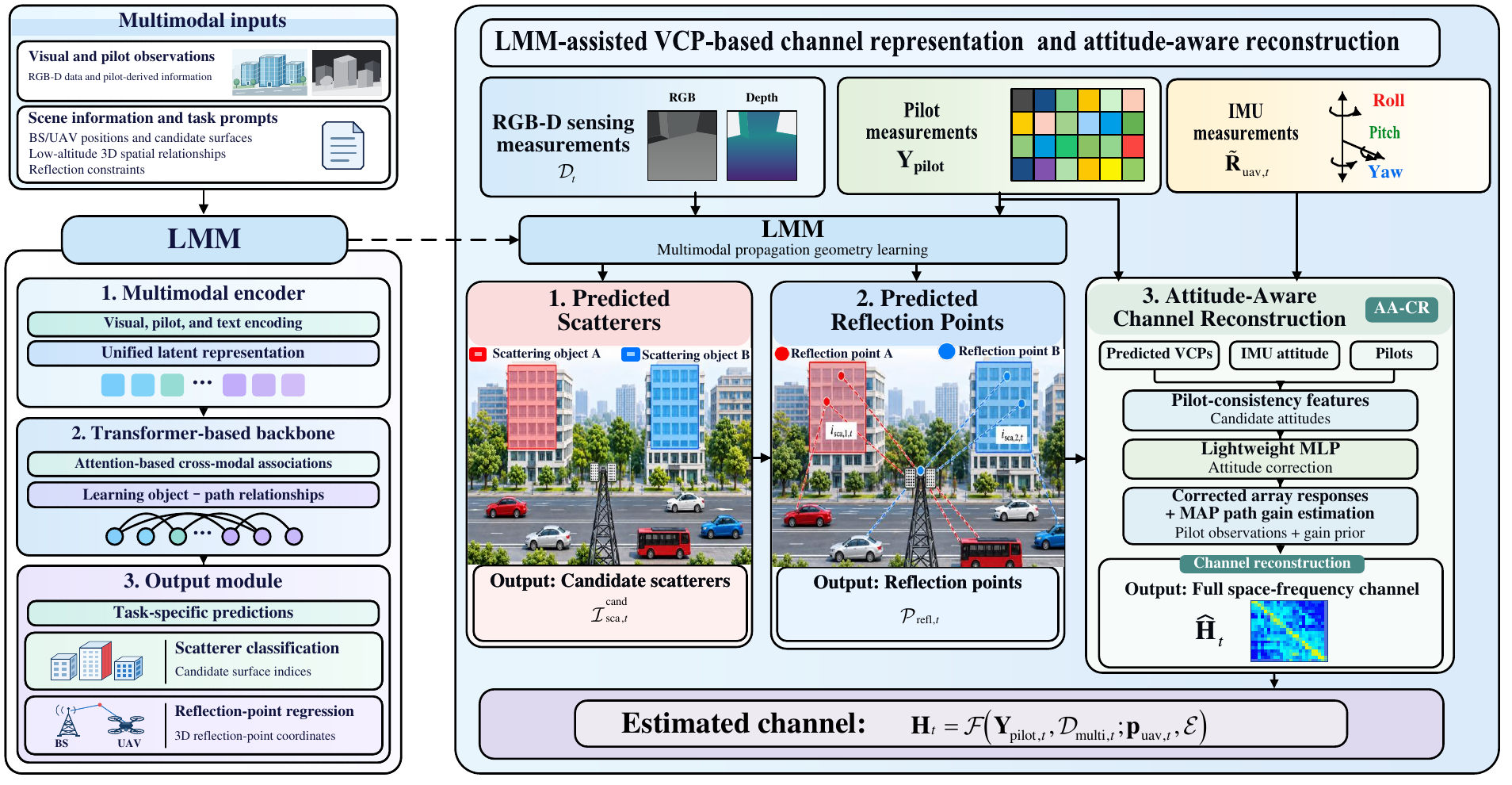}
    \caption{Illustration of low-altitude VCP-based channel representation and attitude-aware reconstruction.}
    \label{fig11112}
\end{figure*}

\vspace{-2mm}

\subsection{Problem Formulation}
\label{sec:problem-formulation}

%基于上述系统模型，本文研究低空 UAV–BS 信道估计问题，旨在联合利用少量含噪导频观测 \(\mathbf Y_{\mathrm{pilot},t}\) 与可用的多模态信息，获得信道矩阵 \(\mathbf H_t\) 的估计 \(\widehat{\mathbf H}_t\)。前述导频测量与几何信道模型表明，导频仅提供完整信道的压缩观测，而阵列响应同时依赖传播几何与无人机姿态。因此，完整信道重建面临以下两个挑战：

Building on the above system model, we investigate low-altitude UAV-BS channel estimation by jointly exploiting limited noisy pilot observations $\mathbf Y_{\mathrm{pilot},t}$ and multimodal sensing information $\mathcal D_{\mathrm{multi},t}$ to obtain an estimate $\widehat{\mathbf H}_t$ of the full space-frequency domain channel $\mathbf H_t$. This estimation process is expressed as
\vspace{-2mm}
\begin{equation}
    \widehat{\mathbf H}_t
    =
    \mathcal F\!\left(
    \mathbf Y_{\mathrm{pilot},t},
    \mathcal D_{\mathrm{multi},t}
    \,;\,
    \mathbf p_{\mathrm{uav},t},
    \mathcal E
    \right)
    \in
    \mathbb C^{N_{\mathrm{uav}}\times N_{\mathrm{bs}}\times S}.
    \label{eq:channel-estimation-mapping}
\end{equation}
where $\mathcal F(\cdot)$ denotes the overall channel estimation mapping to be developed, and \(\mathbf p_{\mathrm{uav},t}\) and \(\mathcal E\) denote the UAV position and environmental information, respectively.

The preceding models indicate that pilots provide compressed observations of the full channel, while the array channel response depends jointly on propagation geometry, UAV attitude, and complex path gains.
\color{black}
Consequently, exploiting multimodal information to provide additional propagation geometry constraints for full channel reconstruction from limited pilot observations presents two interrelated challenges:
\begin{itemize}
    \item     First, complex three-dimensional geometry and blockage
    conditions in low-altitude environments complicate
    propagation path identification, necessitating the
    identification of effective scatterers and reflection
    points from multimodal observations to obtain physically
    consistent propagation geometry.
    \item      Second, even with known propagation geometry, noisy IMU attitude estimates may introduce array response mismatch,
    necessitating attitude correction and complex path gain
    estimation from limited pilot observations for accurate
    full channel reconstruction.
\end{itemize}
\color{black}
To address these challenges, the next section presents the proposed AA-LMM-CE framework, which integrates LMM-based propagation geometry learning tailored to low-altitude scenarios with pilot-assisted attitude-aware channel reconstruction to estimate the full frequency-domain channel.

\vspace{-3mm}

\section{Proposed AA-LMM-CE Framework}\label{Proposed Attitude-Aware LMM-Aided Channel Estimation}

\color{black}
To reconstruct the full array channel in low-altitude UAV
communications from limited pilot observations, we propose
the AA-LMM-CE framework, which performs propagation geometry
inference followed by attitude-aware channel reconstruction.
Specifically, we design task-specific prompts incorporating
low-altitude environmental information and three-dimensional
spatial relationships to guide the LMM in predicting
scatterer indices and reflection points from visual
observations, from which path angles and delays are
geometrically derived.
Given the inferred propagation geometry, the AA-CR module
uses pilot-consistency features to guide a lightweight
network in correcting coarse IMU attitude estimates.
The corrected array responses and a path-gain prior
are then used to estimate complex path gains, enabling
reconstruction of the full frequency-domain channel
from the predicted geometry.
\color{black}

\vspace{-2mm}

\subsection{Low-Altitude 	VCP-Based Channel Representation and Reconstruction}\label{Low-Altitude UAV MIMO Channel Representation and Reconstruction}

\color{black}
Before presenting the implementation of the proposed AA-LMM-CE algorithm, we introduce the principles of low-altitude channel representation and reconstruction, as illustrated in Fig.~\ref{fig11112}. 
We first describe the transformation from VCPs to GCPs, explaining how path angles and propagation delays are derived from the UAV position, scatterer indices, and reflection-point locations, and how surface geometry and material properties are used to characterize path gains. 
Building on this formulation, we introduce IMU-assisted attitude-dependent channel reconstruction, which uses pilot observations to correct noisy attitude estimates and estimates complex path gains using the corrected array responses. 
The full frequency-domain channel is then reconstructed by superposing the contributions of individual paths.
\color{black}

%\subsection{视觉信道参数到几何信道参数的转换}
\subsubsection{Transformation From VCPs to GCPs}

\color{black}
To establish the transformation from VCPs to GCPs, we first define the VCPs and the associated environmental information. We then derive the path angles, propagation delays, and incidence angles, and describe the roles of surface geometry and material properties in path-gain modeling.
\color{black}
%对于单次反射路径，散射体索引标识参与反射的环境表面，反射点确定反射发生的空间位置。结合基站与无人机位置，可推导路径角度和传播时延，并利用表面几何与材料属性建立路径增益模型。因此，将时刻 \(t\) 的视觉信道参数（VCP）定义为
For a single-bounce reflected path, the scatterer index identifies the reflecting surface, while the reflection point specifies the spatial location of the reflection. Together with the BS and UAV positions, this information determines the path angles and propagation delay, whereas the surface geometry and material properties provide a basis for path-gain modeling. Accordingly, the VCPs at time $t$ are defined as \cite{kim2026large}
\begin{equation}
\mathcal V_t
\triangleq
\left(
\mathbf p_{\mathrm{uav},t},
\mathcal I_{\mathrm{sca},t},
\mathcal P_{\mathrm{refl},t}
\right),
\end{equation}
%其中，\(\mathbf p_{\mathrm{uav},t}\in\mathbb R^3\) 为无人机位置，\(\mathcal I_{\mathrm{sca},t}=\{i_{\mathrm{sca},l,t}\}_{l=1}^{L_t^{\mathrm{NLoS}}}\) 和 \(\mathcal P_{\mathrm{refl},t}=\{\mathbf p_{\mathrm{refl},l,t}\}_{l=1}^{L_t^{\mathrm{NLoS}}}\) 分别为散射体索引集合和对应的反射点集合，\(L_t^{\mathrm{NLoS}}\) 为有效单次反射路径数量。环境信息记为 \(\mathcal E=\{(\partial\mathcal M_i,c_i)\}_{i\in\mathcal I_{\mathrm{obj}}}\)，其中，\(\partial\mathcal M_i\) 和 \(c_i\) 分别描述候选表面的几何范围与类别。
where \(\mathbf p_{\mathrm{uav},t}\!\in\!\mathbb R^3\) denotes the UAV position, \(\mathcal I_{\mathrm{sca},t}\!=\!\{i_{\mathrm{sca},l,t}\}_{l=1}^{L_t^{\mathrm{NLoS}}}\) and \(\mathcal P_{\mathrm{refl},t}\!=\!\{\mathbf p_{\mathrm{refl},l,t}\}_{l=1}^{L_t^{\mathrm{NLoS}}}\) denote the set of scatterer indices and the set of corresponding reflection points, respectively.
\(L_t^{\mathrm{NLoS}}\) is the number of effective single-reflection paths. 
The environmental information is represented by \(\mathcal E\!=\!\{(\partial\mathcal M_i,c_i)\}_{i\in\mathcal I_{\mathrm{obj}}}\), where \(\partial\mathcal M_i\) and \(c_i\) specify the geometric extent and category of the \(i\)-th candidate surface, respectively.

%所提传播几何学习模块通过散射体分类确定参与反射的表面，再通过反射点回归确定路径与表面的交互位置。由此，视觉预测结果可依据物理几何关系转换为路径参数。令 \(a\in\{\mathrm{bs},\mathrm{uav}\}\) 表示基站或无人机。沿用从收发端指向反射点的方向约定，第 \(l\) 条路径在对应阵列局部坐标系中的相对位置为
The proposed propagation geometry learning module identifies the reflecting surfaces through scatterer classification and then determines the locations of path-surface interactions through reflection point regression.
The resulting visual predictions can thus be converted into path parameters based on physical geometric relationships.
Let \(a\!\in\!\{\mathrm{bs},\mathrm{uav}\}\) denote either the BS or the UAV.
Following the convention that each path direction points from the corresponding transmitter or receiver toward the reflection point, the relative position vector for the \(l\)th path in the local coordinate system of the corresponding array is given by
\vspace{-2mm}
\begin{equation}
\mathbf r_{a,l,t}
=
\mathbf R_{a,t}^{T}
\left(
\mathbf p_{\mathrm{refl},l,t}
-
\mathbf p_{a,t}
\right),
\end{equation}
%其中，\(\mathbf R_{a,t}\in\mathrm{SO}(3)\) 将阵列局部坐标转换至全局坐标；基站位置与朝向固定，即 \(\mathbf p_{\mathrm{bs},t}=\mathbf p_{\mathrm{bs}}\)、\(\mathbf R_{\mathrm{bs},t}=\mathbf R_{\mathrm{bs}}\)。两端路径的天顶角与方位角统一表示为
where \(\mathbf R_{a,t}\!\in\!\mathrm{SO}(3)\) transforms coordinates from the local array frame to the global frame; the BS position and orientation remain fixed, i.e., \(\mathbf p_{\mathrm{bs},t}\!=\!\mathbf p_{\mathrm{bs}}\) and \(\mathbf R_{\mathrm{bs},t}\!=\!\mathbf R_{\mathrm{bs}}\).
The path zenith and azimuth angles at either end are expressed in a unified form as
\vspace{-2mm}
\begin{equation}
\theta_{a,l,t}
=
\arccos
\left(
\frac{[\mathbf r_{a,l,t}]_3}
{\|\mathbf r_{a,l,t}\|_2}
\right),
\phi_{a,l,t}
=
\operatorname{atan2}
\left(
[\mathbf r_{a,l,t}]_2,
[\mathbf r_{a,l,t}]_1
\right).
\end{equation}
%定义反射点至两端的距离为 \(d_{a,l,t}=\|\mathbf p_{\mathrm{refl},l,t}-\mathbf p_{a,t}\|_2\)，收发端直线距离为 \(d_{0,t}=\|\mathbf p_{\mathrm{bs}}-\mathbf p_{\mathrm{uav},t}\|_2\)。反射路径的传播时延为
Define the distance from the reflection point to either end as \(d_{a,l,t}\!=\!\|\mathbf p_{\mathrm{refl},l,t}-\mathbf p_{a,t}\|_2\) and the straight-line distance between the transmitter and receiver as \(d_{0,t}\!=\!\|\mathbf p_{\mathrm{bs}}-\mathbf p_{\mathrm{uav},t}\|_2\).
The propagation delay of the reflected path is given by
\vspace{-2mm}
\begin{equation}
\tau_{l,t}
=
\frac{d_{\mathrm{bs},l,t}+d_{\mathrm{uav},l,t}}{c_0},
\end{equation}
%其中，\(c_0\) 为光速。在单次镜面反射条件下，表面法线平分从反射点分别指向收发端的两个方向之间的夹角，因此，相对于法线的入射角可写为
where \(c_0\) denotes the speed of light.
For a single specular reflection, the surface normal bisects the angle between the two directions pointing from the reflection point toward the transmitter and receiver, respectively; hence, the incidence angle measured relative to the normal can be written as
\vspace{-2mm}
\begin{equation}
\psi_{l,t}
=
\frac{1}{2}
\arccos
\left(
\frac{
d_{\mathrm{bs},l,t}^{2}
+
d_{\mathrm{uav},l,t}^{2}
-
d_{0,t}^{2}
}{
2d_{\mathrm{bs},l,t}d_{\mathrm{uav},l,t}
}
\right).
\end{equation}

%传播距离和入射角结合散射体材料属性，可用于描述传播衰减与反射损耗；两端局部路径角度进一步决定天线方向增益。散射体类别为材料参数提供先验，但不能唯一确定实际路径复增益，因此，后续仍需利用导频进行增益估计。对于 LoS 路径，其角度由收发端位置直接确定，时延为 \(\tau_{0,t}=d_{0,t}/c_0\)，并依据可见性决定是否纳入有效路径集合 \(\mathcal L_t\)。将各条有效路径的角度、时延及复增益组成几何信道参数（GCP）集合：
The propagation distances and incidence angle, together with the material properties of the scatterer, can be used to characterize propagation attenuation and reflection loss; the local path angles at both ends further determine the directional antenna gains.
The scatterer category provides prior information about the material parameters but does not uniquely determine the actual complex path gain; therefore, subsequent pilot-based gain estimation is still required.
For the LoS path, the angles are determined directly from the transmitter and receiver positions, the delay is \(\tau_{0,t}\!=\!d_{0,t}/c_0\), and inclusion in the effective path set \(\mathcal L_t\) is determined by LoS visibility.
The angles, delay, and complex gains of each effective path are collected into the GCP set as
\vspace{-1mm}
\begin{equation}
\mathcal G_t
\triangleq
\left\{
\left(
\theta_{\mathrm{bs},l,t},
\phi_{\mathrm{bs},l,t},
\theta_{\mathrm{uav},l,t},
\phi_{\mathrm{uav},l,t},
\tau_{l,t},
\boldsymbol\rho_{l,t}
\right)
\right\}_{l\in\mathcal L_t},
\end{equation}
%其中，\(\boldsymbol\rho_{l,t}=[\rho_{l,t}[s]]_{s=0}^{S-1}\) 为各子载波上的路径复增益。在给定材料参数模型及阵列配置的条件下，VCP 到 GCP 的转换及信道合成关系可表示为
where \(\boldsymbol\rho_{l,t}\!=\![\rho_{l,t}[s]]_{{s=0}}^{{S-1}}\) contains the complex path gains across the subcarriers.
Given a material parameter model and the array configuration, the VCP-to-GCP transformation \cite{kim2026large} and channel synthesis can be expressed as \cite{kim2026large111}  
\vspace{-1mm}
\begin{equation}
\mathcal G_t
=
f_{\mathrm{conv}}
\left(
\mathcal V_t,\mathbf R_{\mathrm{uav},t};\mathcal E
\right),
\qquad
\mathbf H_t
=
f_{\mathrm{geo}}(\mathcal G_t),
\end{equation}
%其中，\(f_{\mathrm{conv}}\) 描述视觉反射信息到路径参数的物理转换，\(f_{\mathrm{geo}}\) 根据物理阵列模型叠加各条路径，得到完整频域信道。该关系提供了从视觉环境信息到信道的结构化表示。
where \(f_{\mathrm{conv}}\) describes the physical transformation from visual reflection information to path parameters, while \(f_{\mathrm{geo}}\) superposes the contributions of individual paths according to the physical array model to obtain the full frequency-domain channel.
\color{black}
The above relationships describe how propagation geometry is determined from VCPs and combined with path gains to form GCPs. In practical channel reconstruction, the UAV attitude is also required to construct the corresponding array response vectors, enabling reconstruction of the full channel by superposing the contributions of individual paths, as detailed in the following subsection.
\color{black}

\subsubsection{IMU-Assisted Attitude-Dependent MIMO Channel Reconstruction From Path Geometry}

%实际系统通过机载 IMU 获得无人机姿态，但姿态误差会改变局部路径角度，进而引起阵列响应失配。即使无人机位置及反射点保持不变，不同姿态仍可能对应不同的 MIMO 信道。因此，本文在预测传播几何的基础上，利用导频观测校正含噪姿态，并估计各条路径的复增益。
%给定预测的 VCP \(\widehat{\mathcal V}_t\) 和候选姿态 \(\mathbf R\)，第 \(l\) 条路径在子载波 \(s\) 上的单位增益响应为

\color{black}
Building on the above propagation geometry, we combine IMU-based attitude estimates with pilot observations for channel reconstruction, using pilot-assisted attitude correction to mitigate array response mismatch and estimating the complex path gains.
\color{black}
Given the predicted VCPs $\widehat{\mathcal V}_t$ and a candidate attitude $\mathbf R$, the unit-gain response of the $l$-th path on subcarrier $s$ is
\vspace{-1mm}
\begin{equation}
\mathbf B_{l,t}[s;\mathbf R]
=
e^{-j2\pi\nu_s\widehat\tau_{l,t}}
\widehat{\mathbf a}_{\mathrm{uav},l,t}^{*}[s;\mathbf R]\,
\widehat{\mathbf a}_{\mathrm{bs},l,t}^{T}[s],
\end{equation}
where $\widehat\tau_{l,t}$ is the predicted path delay, and the array responses at both ends are determined by the predicted path directions and the corresponding array orientations. Assuming approximately constant complex path gains across the considered subcarriers, i.e., $\rho_{l,t}[s]\approx\rho_{l,t}$, applying the known pilot measurement operator to the path responses yields
\vspace{-1mm}
\begin{equation}
\boldsymbol y_t
\approx
\mathbf A_t(\mathbf R)\boldsymbol\rho_t
+
\boldsymbol z_t,
\label{eq:pilot-observation-model}
\end{equation}
where $\boldsymbol y_t$ is the vectorized pilot observation, $\boldsymbol\rho_t$ is the complex path gain vector, and $\boldsymbol z_t$ is the observation noise. The matrix $\mathbf A_t(\mathbf R)$ incorporates the path responses, transmit and receive beamforming, power scaling, and pilot subcarrier selection.
%由于姿态误差影响阵元间的相对相位，而路径复增益仅提供共同的复数权重，仅调整增益通常无法补偿姿态误差造成的响应失配。
Attitude errors perturb the relative phases across antenna elements, whereas each complex path gain provides only a common scalar weight. Consequently, adjusting the path gains alone generally cannot compensate for attitude-induced array response mismatch.
To address this issue, the proposed AA-CR module exploits the consistency between pilot observations and candidate attitude responses to guide a lightweight network in predicting a continuous rotation correction $\widehat{\boldsymbol\delta}_t$. The corrected attitude is
\vspace{-1mm}
\begin{equation}
\widehat{\mathbf R}_{\mathrm{uav},t}
=
\widetilde{\mathbf R}_{\mathrm{uav},t}
\operatorname{Exp}
\left(
[\widehat{\boldsymbol\delta}_t]_{\times}
\right),
\label{eq:attitude-update}
\end{equation}
where $\widetilde{\mathbf R}_{\mathrm{uav},t}$ is the IMU-based attitude estimate and $[\cdot]_{\times}$ denotes the skew-symmetric matrix operator. The exponential map ensures that the corrected attitude remains in $\mathrm{SO}(3)$.
Using the corrected array responses, the complex path gains are estimated with gain priors derived from the training data. The full frequency-domain channel of the onboard array before combining is then reconstructed as
\vspace{-1mm}
\begin{equation}
\widehat{\mathbf H}_t[s]
=
\sum_{l\in\widehat{\mathcal L}_t}
\widehat\rho_{l,t}\,
\mathbf B_{l,t}
\left[s;\widehat{\mathbf R}_{\mathrm{uav},t}\right]
\in
\mathbb C^{N_{\mathrm{uav}}\times N_{\mathrm{bs}}},
\label{eq:full-channel-reconstruction}
\end{equation}
where $\widehat{\mathcal L}_t$ denotes the set of paths retained based on the predicted geometry.
\color{black}
The full frequency-domain channel is thus reconstructed by superposing the path responses determined by the predicted propagation geometry and corrected attitude, weighted by the pilot-estimated complex path gains.

Building on the above relationships, the AA-LMM-CE framework is implemented through the following three components.
Sections~\ref{subsec:lmm-scatterer-classification} and~\ref{subsec:lmm-reflection-regression} perform scatterer classification and reflection-point regression, respectively, to obtain the predicted VCPs. Section~\ref{subsec:pilot-assisted-aa-cr} then combines these predictions with IMU-based attitude estimates and pilot observations for attitude correction, gain estimation, and channel reconstruction.
This completes the channel reconstruction process.
\color{black}

\vspace{-3mm}

\subsection{LMM-Based Scatterer Index Classification}
\label{subsec:lmm-scatterer-classification}

\color{black}
Before introducing scatterer index classification, we briefly describe the basic architecture of an LMM and how it processes visual and textual information. An LMM typically comprises a multimodal encoder, a Transformer-based backbone, and an output module \cite{liu2023visual}. The encoder maps image and text inputs into a unified latent representation, while the backbone establishes cross-modal associations through attention mechanisms \cite{kim2026large}. The output module then generates task-specific predictions. Compared with text-only large language models (LLMs) \cite{zhuang2026olam}, LMMs combine object appearance and spatial structure from visual observations with scene information and task requirements conveyed through text, providing complementary information for environmental understanding and geometric inference \cite{kim2026large111}.

In this work, the LMM jointly analyzes RGB-D observations, transceiver positions, and candidate surface information. Task-specific prompts incorporating three-dimensional spatial relationships in low-altitude environments and reflection constraints guide the model in learning associations between environmental objects and propagation paths, supporting scatterer classification
\footnote{Prior to scatterer classification, coarse estimates
of GCPs, including path angles,
delays, and gains, can be obtained from limited pilot
observations using subspace-based, compressive sensing-based,
or deep learning-based parameter estimation methods \cite{zhu2024joint,zhuang2026dmrs,kim2026large},
providing initial information for subsequent propagation
geometry inference.}
in this subsection and reflection-point regression 
in Section~\ref{subsec:lmm-reflection-regression}.
\color{black}
%候选散射表面的索引集合记为 \(\mathcal I_{\mathrm{obj}}\)。考虑到低空传播的三维几何特征，同一建筑物的不同立面与屋顶可能形成不同的反射路径，因此分别为其分配独立索引。候选表面 \(i\) 的环境信息为 \(\mathcal E_i=(\partial\mathcal M_i,c_i)\)，其中，\(\partial\mathcal M_i\) 和 \(c_i\) 分别表示表面的几何范围与类别，整体环境信息为 \(\mathcal E=\{\mathcal E_i\}_{i\in\mathcal I_{\mathrm{obj}}}\)。定义表面 \(i\) 在时刻 \(t\) 的二元散射体指示变量为
Let $\mathcal I_{\mathrm{obj}}$ denote the index set of candidate scattering surfaces. Owing to the three-dimensional geometry of low-altitude propagation, different facades and rooftops of the same building may support distinct reflection paths and are therefore assigned separate indices. The environmental information associated with candidate surface $i$ is $\mathcal E_i=(\partial\mathcal M_i,c_i)$, where $\partial\mathcal M_i$ and $c_i$ specify its geometric extent and class, respectively. The overall environmental information is $\mathcal E=\{\mathcal E_i\}_{i\in\mathcal I_{\mathrm{obj}}}$. We define the binary scatterer indicator for surface $i$ at time $t$ as
\vspace{-2mm}
\begin{equation}
\chi_{i,t}
=
\begin{cases}
1, & \text{if surface $i$ supports a valid single-bounce path},\\
0, & \text{otherwise}.
\end{cases}
\label{eq:cls-scatterer-indicator}
\end{equation}
%在单次镜面反射假设下，有效路径要求反射点位于候选表面范围内、满足镜面反射定律，且基站至反射点、反射点至无人机的两段路径均无遮挡。因此，前述 VCP 中的散射体索引集合可表示为
Under the single-bounce specular-reflection assumption, a valid path requires a reflection point within the candidate surface, satisfaction of the specular reflection law, and unobstructed BS-to-reflection-point and reflection-point-to-UAV segments. Accordingly, the scatterer index set in the VCP representation can be expressed as
$
\mathcal I_{\mathrm{sca},t}
=
\left\{
i\in\mathcal I_{\mathrm{obj}}:
\chi_{i,t}=1
\right\},
\label{eq:cls-true-scatterer-set}
$
%其中，\(i\) 为候选表面索引；将有效反射路径按 \(l\) 编号后，第 \(l\) 条路径对应的表面索引记为 \(i_{\mathrm{sca},l,t}\)。
where $i$ indexes candidate surfaces. Once the valid reflected paths are indexed by $l$, the surface index associated with the $l$th path is denoted by $i_{\mathrm{sca},l,t}$.
Let the RGB-D visual observations be
$
\mathcal D_t
\triangleq
\left\{
\left(
\mathbf I_{\mathrm{RGB},t}^{(c)},
\mathbf D_{\mathrm{depth},t}^{(c)}
\right)
\right\}_{c=1}^{N_{\mathrm{cam}}}.
\label{eq:cls-rgbd-observations}
$
%其中，\(N_{\mathrm{cam}}\) 为摄像头数量。假设视觉观测已与环境地图完成空间配准，并与无人机位置在时间上对齐，则候选表面 \(i\) 对应的多模态输入为
Assuming that the visual observations are spatially registered with the environmental map and temporally aligned with the UAV position, the multimodal input associated with candidate surface $i$ is
\vspace{-1mm}
\begin{equation}
\mathcal X_{i,t}
\triangleq
\left(
\mathcal D_t,
\mathbf Y_{\mathrm{pilot},t},
\mathbf p_{\mathrm{bs}},
\mathbf p_{\mathrm{uav},t},
\mathcal E_i
\right).
\label{eq:cls-multimodal-input}
\end{equation}

The LMM combines object semantics, occlusion cues, and spatial relationships extracted from the visual observations with the transceiver positions and candidate surface geometry to predict the probability that the surface supports a valid reflection path \cite{kim2026large,kim2026large111}:
\vspace{-1mm}
\begin{equation}
q_{i,t}
=
f_{\mathrm{cls},\boldsymbol\Theta}
\left(
\mathcal X_{i,t};
\mathcal Q_{\mathrm{sca},i,t}
\right)
\in[0,1],
\label{eq:cls-lmm-mapping}
\end{equation}
where $\boldsymbol\Theta$ denotes the classification model parameters, $\mathcal Q_{\mathrm{sca},i,t}$ is the classification prompt, and $q_{i,t}$ estimates the conditional probability of $\chi_{i,t}=1$ given the input. 
%由于多个表面可能同时形成有效反射路径，模型对各候选表面分别进行二元判决，各预测概率之和不要求为 1。
Since multiple surfaces may simultaneously support valid reflected paths, a binary decision is made for each candidate surface, and the predicted probabilities need not sum to one.

%针对低空 UAV 三维移动引起的有效反射表面与遮挡关系变化，本文设计适配低空传播场景的任务特定提示，将 UAV 位置、收发端与地面及建筑物之间的三维空间关系，以及反射规律和路径无遮挡约束融入任务描述，引导 LMM 结合视觉观测识别有效散射体索引。提示由输入输出描述、场景说明和任务指令三部分组成，具体如下：
\color{black}
To account for changes in reflection and blockage conditions caused by  UAV mobility, we design task-specific prompts that incorporate the UAV position, three-dimensional spatial relationships between the transceivers and environmental surfaces, and reflection and unobstructed-path constraints to guide the LMM in identifying valid scatterers from visual observations. The prompts comprise an input-output description, a scenario specification, and a task instruction, as follows:
\begin{itemize}
    \item \textbf{Input-output description:}
    \textit{``The inputs are RGB-D observations of the low-altitude scene, the BS position, the UAV horizontal position and altitude, and the geometric extent and class of the candidate ground or building surface. The output is the probability that this surface supports a valid single-bounce NLoS reflection path at the current UAV position.''}

    \item \textbf{Scenario specification:}
    \textit{``Consider a low-altitude scenario in which the ground and buildings contribute to reflection and blockage. The BS is located at $\mathbf p_{\mathrm{bs}}$, the UAV at $\mathbf p_{\mathrm{uav},t}$, and the candidate surface information is $\mathcal E_i=(\partial\mathcal M_i,c_i)$. All geometry is expressed in a common global coordinate frame, and single-bounce specular reflection is assumed. The validity of the candidate surface depends on the current UAV horizontal position and altitude.''}

    \item \textbf{Task instruction:}
    \textit{``Using visual occlusion cues and the current UAV horizontal position and altitude, determine whether a reflection point exists within the candidate surface that satisfies the specular reflection law and yields two unobstructed propagation segments. Evaluate the complete three-dimensional path rather than relying solely on its horizontal projection or image visibility. Return the surface index and its probability of supporting a valid reflection path in the specified format.''}
\end{itemize}
\color{black}
For training, we construct the labeled dataset
$
\mathscr D_{\mathrm{cls}}
=
\left\{
(\mathcal X_{i,t},\chi_{i,t}):
(i,t)\in\Omega_{\mathrm{cls}}
\right\},
\label{eq:cls-training-dataset}
$
where $\Omega_{\mathrm{cls}}$ denotes the set of candidate-surface and time index pairs for the training samples. 
 To mitigate imbalance between positive and negative samples, we adopt a weighted binary cross-entropy loss
\vspace{-2mm}
\begin{equation}
    \mathcal L_{\mathrm{cls}}\!=\!
    -\frac{1}{|\Omega_{\mathrm{cls}}|}
    \!\sum_{(i,t)\in\Omega_{\mathrm{cls}}}\!
    \big[
    w_1\chi_{i,t}\log q_{i,t}
    \!+\!
    w_0(1\!-\!\chi_{i,t})\log(1\!-\!q_{i,t})
    \big],
    \label{eq:cls-weighted-bce}
\end{equation}
where $w_1$ and $w_0$ are the weights assigned to positive and negative samples, respectively.
During inference, the predicted indicator is obtained by thresholding
$
\widehat\chi_{i,t}
=
\mathbb I
\left\{
q_{i,t}\geq\delta_{\mathrm{cls}}
\right\},
\label{eq:cls-threshold-decision}
$
where $\delta_{\mathrm{cls}}$ is the classification threshold and $\mathbb I\{\cdot\}$ denotes the indicator function. The classification module outputs the candidate scatterer index set
\vspace{-1mm}
\begin{equation}
\widehat{\mathcal I}_{\mathrm{sca},t}^{\mathrm{cand}}
=
\left\{
i\in\mathcal I_{\mathrm{obj}}:
\widehat\chi_{i,t}=1
\right\}.
\label{eq:cls-candidate-index-set}
\end{equation}
\color{black}
%所得候选集合随后输入反射点回归模块，以确定各候选表面上的反射位置。
This set specifies the candidate surfaces for subsequent reflection-point regression. For each candidate surface, Section~\ref{subsec:lmm-reflection-regression} uses the corresponding multimodal input $\mathcal X_{i,t}$ to predict the reflection point and applies geometric and visibility checks to retain valid reflected paths.
\color{black}

 \vspace{-3mm}

\subsection{LMM-Based Reflection-Point Regression}
\label{subsec:lmm-reflection-regression}

%给定上一模块输出的候选散射体索引集合，本文利用 LMM 融合 RGB-D 视觉观测、收发端位置与候选表面信息，将反射点预测建模为受表面几何与镜面反射约束的三维坐标回归问题。
\color{black}
Given the candidate scatterer index set $\widehat{\mathcal I}_{\mathrm{sca},t}^{\mathrm{cand}}$ obtained in Section~\ref{subsec:lmm-scatterer-classification}, we employ an LMM to combine RGB-D visual observations, transceiver positions, and candidate surface information to predict the reflection point on each candidate surface. This task is formulated as three-dimensional coordinate regression subject to surface geometry and specular-reflection constraints.
\color{black}
%具体地，将候选表面建模为有限平面片，在非退化条件下，每个表面至多对应一个单次镜面反射点。对于 \(i\in\widehat{\mathcal I}_{\mathrm{sca},t}^{\mathrm{cand}}\)，沿用 B 节定义的多模态输入 \(\mathcal X_{i,t}\)，由 LMM 的回归头输出初始反射点：
Specifically,  each candidate surface is modeled as a finite planar patch that admits at most one single-bounce specular reflection point under nondegenerate conditions. For $i\in\widehat{\mathcal I}_{\mathrm{sca},t}^{\mathrm{cand}}$, we reuse the multimodal input $\mathcal X_{i,t}$ defined in Section~\ref{subsec:lmm-scatterer-classification}. The LMM produces an initial reflection-point estimate through a regression head
\vspace{-2mm}
\begin{equation}
\widetilde{\mathbf p}_{\mathrm{refl},i,t}
=
f_{\mathrm{reg},\boldsymbol\Phi}
\left(
\mathcal X_{i,t};
\mathcal Q_{\mathrm{refl},i,t}
\right)
\in\mathbb R^3,
\label{eq:refl-lmm-regression}
\end{equation}
%其中，\(\boldsymbol\Phi\) 为回归模型参数，\(\mathcal Q_{\mathrm{refl},i,t}\) 为回归提示，预测坐标在与前文一致的全局坐标系中表示。
where $\boldsymbol\Phi$ denotes the regression model parameters and $\mathcal Q_{\mathrm{refl},i,t}$ is the regression prompt. The predicted coordinates are expressed in the same global coordinate frame used in the preceding sections.
\color{black}
%回归提示由输入输出描述、场景说明和任务指令组成，各部分内容如下。
To account for reflection-point variations caused by  UAV mobility, we design regression prompts that incorporate relative transceiver heights, surface orientations and boundaries, and reflection-law constraints to guide the LMM in predicting three-dimensional reflection points in low-altitude scenarios. The prompts are specified as follows:
%- 输入输出描述：
%“输入包括候选表面几何范围与类别及RGB-D 视觉观测，收发端位置，重点利用 RGB-D 深度信息、UAV 三维位置与表面几何。输出为候选表面内反射点的三维全局坐标。”
%- 场景说明：
%“基站与 UAV 分别位于 \(\mathbf p_{\mathrm{bs}}\) 和 \(\mathbf p_{\mathrm{uav},t}\)，候选表面为有限平面片 \(\partial\mathcal M_i\)。UAV 水平位置与高度的变化会改变其相对于反射表面的几何关系，使反射点沿地面或建筑物表面变化。预测应同时考虑收发端相对高度、表面朝向及边界。”
%- 任务指令：
%“结合视觉深度信息与三维收发几何，定位当前 UAV 位置对应的反射点，重点考虑高度差对反射位置的影响。预测点应位于指定表面边界内，并使入射方向、反射方向与表面法线共面，且入射角等于反射角。按指定格式返回候选表面索引及反射点三维坐标。”
\begin{itemize}
    \item \textbf{Input-output description:}
    \textit{“The inputs are the geometric extent and class of the candidate surface, RGB-D visual observations, and transceiver positions, with particular emphasis on depth information, the three-dimensional UAV position, and surface geometry. The output is the three-dimensional global coordinate of a reflection point within the candidate surface.”}

    \item \textbf{Scenario specification:}
    \textit{``The BS and UAV are located at \(\mathbf p_{\mathrm{bs}}\) and \(\mathbf p_{\mathrm{uav},t}\), respectively, and the candidate surface is a finite planar patch \(\partial\mathcal M_i\). Changes in UAV horizontal position and altitude alter its geometric relationship with the reflecting surface, shifting the reflection point along the ground or building surface. Prediction should jointly account for the relative heights of the transceivers, surface orientation, and surface boundaries.''}

    %- 任务指令：结合视觉深度信息与三维收发几何，定位当前 UAV 位置对应的反射点，重点考虑高度差对反射位置的影响。预测点应位于指定表面边界内，并使入射方向、反射方向与表面法线共面，且入射角等于反射角。按指定格式返回候选表面索引及反射点三维坐标。”

    \item \textbf{Task instruction:}
    \textit{``Combine visual depth information with the three-dimensional transceiver geometry to locate the reflection point corresponding to the current UAV position, paying particular attention to the effect of height differences on the reflection location. The predicted point must lie within the specified surface boundaries, with the incident direction, reflected direction, and surface normal lying in the same plane and the angle of incidence equal to the angle of reflection. Return the candidate surface index and three-dimensional reflection-point coordinates in the specified format.''}
\end{itemize}
\color{black}
%为保证预测点位于候选表面内，将初始输出投影至有限平面片：
To ensure that the predicted point lies within the candidate surface, the initial estimate is projected onto the finite planar patch:
\vspace{-2mm}
\begin{equation}
\widehat{\mathbf p}_{\mathrm{refl},i,t}
=
\Pi_{\partial\mathcal M_i}
\left(
\widetilde{\mathbf p}_{\mathrm{refl},i,t}
\right),
\label{eq:refl-surface-projection}
\end{equation}
%其中，\(\Pi_{\partial\mathcal M_i}(\mathbf x)\in\operatorname*{argmin}_{\mathbf q\in\partial\mathcal M_i}\|\mathbf q-\mathbf x\|_2^2\) 为最近点投影算子。该操作保证表面约束，但不直接保证镜面反射条件成立，因此进一步引入反射一致性约束。
where $\Pi_{\partial\mathcal M_i}(\mathbf x)\in
\operatorname*{argmin}_{\mathbf q\in\partial\mathcal M_i}
\|\mathbf q-\mathbf x\|_2^2$ denotes the nearest-point projection. This operation enforces the surface constraint but does not directly guarantee specular reflection. 
To address this limitation, we additionally introduce
a specular-reflection consistency constraint.
%令 \(\mathbf e_{a,i,t}=(\mathbf p_{a,t}-\widehat{\mathbf p}_{\mathrm{refl},i,t})/\|\mathbf p_{a,t}-\widehat{\mathbf p}_{\mathrm{refl},i,t}\|_2\)，其中 \(a\in\{\mathrm{bs},\mathrm{uav}\}\)，表示从预测反射点指向对应收发端的全局单位方向。令 \(\mathbf n_{\mathrm{surf},i}\) 为候选表面的单位法向量，镜面反射残差定义为
Define $\mathbf e_{a,i,t}=(\mathbf p_{a,t}-\widehat{\mathbf p}_{\mathrm{refl},i,t})/
\|\mathbf p_{a,t}-\widehat{\mathbf p}_{\mathrm{refl},i,t}\|_2$, for $a\in\{\mathrm{bs},\mathrm{uav}\}$, as the global unit direction vector from the predicted reflection point toward the corresponding transceiver. Let $\mathbf n_{\mathrm{surf},i}$ denote the unit normal of the candidate surface. The specular residual is defined as
\vspace{-2mm}
\begin{equation}
\mathbf e_{\mathrm{spec},i,t}
=
\left(
\mathbf I_3
-
\mathbf n_{\mathrm{surf},i}
\mathbf n_{\mathrm{surf},i}^{T}
\right)
\left(
\mathbf e_{\mathrm{bs},i,t}
+
\mathbf e_{\mathrm{uav},i,t}
\right),
\label{eq:refl-specular-residual}
\end{equation}
%其中，\(\mathbf I_3\) 为三维单位矩阵。镜面反射要求两个方向向量的切向分量相互抵消，因此该残差衡量预测路径对反射定律的偏离程度。
where $\mathbf I_3$ is the three-dimensional identity matrix. Specular reflection requires the tangential components of the two direction vectors to cancel; hence, this residual quantifies the deviation of the predicted path from the reflection law.
%训练仅使用 B 节中满足 \(\chi_{i,t}=1\)、且具有有效反射点标签的样本，其索引集合记为 \(\Omega_{\mathrm{reg},+}\)。令 \(\mathbf p_{\mathrm{refl},i,t}^{\mathrm{gt}}\) 为真实反射点，联合位置误差与镜面反射残差构建训练目标：
Training uses only samples satisfying $\chi_{i,t}=1$, as defined in Section~\ref{subsec:lmm-scatterer-classification}, and having valid reflection-point labels. Let $\Omega_{\mathrm{reg},+}$ denote their index set and $\mathbf p_{\mathrm{refl},i,t}^{\mathrm{gt}}$ the ground-truth reflection point. Defining the position error as $\mathbf e_{\mathrm{pos},i,t}=\widehat{\mathbf p}_{\mathrm{refl},i,t}-\mathbf p_{\mathrm{refl},i,t}^{\mathrm{gt}}$, the training objective combines the position error and the specular residual:
\vspace{-2mm}
\begin{equation}
\mathcal L_{\mathrm{reg}}
=
\frac{1}{|\Omega_{\mathrm{reg},+}|}
\sum_{(i,t)\in\Omega_{\mathrm{reg},+}}
\left(
\|\mathbf e_{\mathrm{pos},i,t}\|_2^2
+
\lambda_{\mathrm{spec}}
\|\mathbf e_{\mathrm{spec},i,t}\|_2^2
\right),
\label{eq:refl-total-loss}
\end{equation}
where $\lambda_{\mathrm{spec}}\geq0$ controls the weight of the specular consistency constraint and $\epsilon_{\mathrm{spec}}$ is the residual tolerance.
%推理阶段，依据 B 节定义的有效路径条件进行几何与可见性检查：要求 \(\|\mathbf e_{\mathrm{spec},i,t}\|_2\leq\epsilon_{\mathrm{spec}}\)，基站与无人机位于反射平面同侧，且两段传播路径均无遮挡。
During inference, geometric and visibility checks are performed according to the valid-path conditions in Section~\ref{subsec:lmm-scatterer-classification}. Specifically, the residual must satisfy $\|\mathbf e_{\mathrm{spec},i,t}\|_2\leq\epsilon_{\mathrm{spec}}$, the BS and UAV must lie on the same side of the reflecting plane, and both propagation segments must be unobstructed.
%令 \(\upsilon_{i,t}\in\{0,1\}\) 表示候选路径是否通过检查，则最终保留的散射体索引集合为
Let $\upsilon_{i,t}\in\{0,1\}$ indicate whether a candidate path passes verification. The retained scatterer index set is
\vspace{-1mm}
\begin{equation}
\widehat{\mathcal I}_{\mathrm{sca},t}
=
\left\{
i\in\widehat{\mathcal I}_{\mathrm{sca},t}^{\mathrm{cand}}:
\upsilon_{i,t}=1
\right\}.
\label{eq:refl-retained-index-set}
\end{equation}
%将保留的表面及对应反射点按路径索引 \(l=1,\ldots,\widehat L_t^{\mathrm{NLoS}}\) 共同编号，其中，\(\widehat L_t^{\mathrm{NLoS}}=|\widehat{\mathcal I}_{\mathrm{sca},t}|\)，得到配对的表面索引 \(\widehat i_{\mathrm{sca},l,t}\) 与反射点 \(\widehat{\mathbf p}_{\mathrm{refl},l,t}\)。由此形成反射点集合 \(\widehat{\mathcal P}_{\mathrm{refl},t}\)，并按照 A 节的 VCP 定义构建 \(\widehat{\mathcal V}_t=(\mathbf p_{\mathrm{uav},t},\widehat{\mathcal I}_{\mathrm{sca},t},\widehat{\mathcal P}_{\mathrm{refl},t})\)。
The retained surfaces and their reflection points are jointly indexed by $l=1,\ldots,\widehat L_t^{\mathrm{NLoS}}$, where $\widehat L_t^{\mathrm{NLoS}}=|\widehat{\mathcal I}_{\mathrm{sca},t}|$, yielding the paired surface indices $\widehat i_{\mathrm{sca},l,t}$ and reflection points $\widehat{\mathbf p}_{\mathrm{refl},l,t}$. 
These reflection points form the set $\widehat{\mathcal P}_{\mathrm{refl},t}$ and, together with the retained scatterer indices and UAV position, yield the predicted VCPs $\widehat{\mathcal V}_t=(\mathbf p_{\mathrm{uav},t},\widehat{\mathcal I}_{\mathrm{sca},t},\widehat{\mathcal P}_{\mathrm{refl},t})$. Following the geometric relationships in Section~\ref{Low-Altitude UAV MIMO Channel Representation and Reconstruction}, the predicted VCPs are used to compute path directions and propagation delays for attitude-aware channel reconstruction in Section~\ref{subsec:pilot-assisted-aa-cr}.

\vspace{-2mm}

\subsection{IMU-Assisted Attitude-Aware Channel Reconstruction}
\label{subsec:pilot-assisted-aa-cr}

%针对 IMU 姿态误差引起的阵列响应失配，本文提出导频辅助的姿态感知信道重构模块（AA-CR），利用候选姿态下的导频一致性特征引导轻量化网络进行连续姿态校正，并结合训练数据构建的增益先验估计路径复增益。该模块接收 B、C 节输出的预测 VCP \(\widehat{\mathcal V}_t\)、含噪 IMU 姿态 \(\widetilde{\mathbf R}_{\mathrm{uav},t}\) 及导频观测 \(\boldsymbol y_t\)，实现 A 节所述的姿态校正与完整信道重构。
Given the predicted VCPs $\widehat{\mathcal V}_t$ from Section~\ref{subsec:lmm-reflection-regression}, we combine the noisy IMU attitude estimate $\widetilde{\mathbf R}_{\mathrm{uav},t}$ with the pilot observation $\boldsymbol y_t$ to perform the attitude-aware channel reconstruction described in Section~\ref{Low-Altitude UAV MIMO Channel Representation and Reconstruction}. Specifically, the AA-CR module uses pilot-consistency features evaluated at candidate attitudes to guide a lightweight network in attitude correction. The corrected array responses and a training-derived gain prior are then used to estimate the complex path gains and complete channel reconstruction.

%沿用前文的重构路径集合 \(\widehat{\mathcal L}_t\)，记路径总数为 \(\widehat L_t=|\widehat{\mathcal L}_t|\)。基于 A 节式（19）的导频观测模型，利用噪声协方差 \(\mathbf C_{z,t}\) 进行白化，得到 \(\breve{\boldsymbol y}_t=\mathbf C_{z,t}^{-1/2}\boldsymbol y_t\) 和 \(\breve{\mathbf A}_t(\mathbf R)=\mathbf C_{z,t}^{-1/2}\mathbf A_t(\mathbf R)\)。
Using the previously defined reconstruction path set $\widehat{\mathcal L}_t$, let $\widehat L_t=|\widehat{\mathcal L}_t|$ denote the total number of paths. Based on the pilot observation model in \eqref{eq:pilot-observation-model}, we whiten the observation and measurement matrix using the noise covariance $\mathbf C_{z,t}$, yielding $\breve{\boldsymbol y}_t=\mathbf C_{z,t}^{-1/2}\boldsymbol y_t$ and $\breve{\mathbf A}_t(\mathbf R)=\mathbf C_{z,t}^{-1/2}\mathbf A_t(\mathbf R)$.
%为提高有限含噪导频下增益估计的稳定性，引入条件先验 \(\boldsymbol\rho_t\mid\mathbf R\sim\mathcal{CN}(\boldsymbol0,\mathbf V_t(\mathbf R))\)。其中，\(\mathbf V_t(\mathbf R)\) 为正定对角矩阵，各路径方差根据对应表面类别与无人机侧局部路径方向，由训练数据统计获得，LoS 路径采用独立类别。全部先验统计量在测试前固定。给定姿态 \(\mathbf R\)，路径复增益的最大后验估计为
To stabilize gain estimation from limited noisy pilots, we introduce the conditional prior $\boldsymbol\rho_t\mid\mathbf R\sim\mathcal{CN}(\boldsymbol0,\mathbf V_t(\mathbf R))$, where $\mathbf V_t(\mathbf R)$ is a positive-definite diagonal matrix. Each path variance is estimated from training data according to the associated surface class and the local path direction at the UAV, with the LoS path assigned a separate class. All prior statistics are fixed before testing. Given an attitude $\mathbf R$, the maximum a posteriori (MAP) estimate of the complex path gains is
\vspace{-1mm}
\begin{equation}
\begin{aligned}
\widehat{\boldsymbol\rho}_t(\mathbf R)
\!=\!
\left(
\breve{\mathbf A}_t^{H}(\mathbf R)
\breve{\mathbf A}_t(\mathbf R)
\!+\!
\mathbf V_t^{-1}(\mathbf R)
\right)^{-1}
\times\!
\breve{\mathbf A}_t^{H}(\mathbf R)
\breve{\boldsymbol y}_t.
\end{aligned}
\label{eq:attitude-map-gain}
\end{equation}
%该估计将训练数据中的增益统计作为正则化约束，利用当前导频观测确定实际路径复增益。
This estimator uses training-derived gain statistics as a regularization constraint, while determining the actual complex path gains from the current pilot observation \cite{prasanna2021mmwave}.
%为提取导频对姿态误差的响应特征，在初始 IMU 姿态附近构建 \(27\) 个候选姿态：
To extract pilot response features associated with attitude errors, we construct  $N_{\mathrm{cand}}$ candidate attitudes around the initial IMU estimate
\vspace{-1mm}
\begin{equation}
\begin{aligned}
\mathbf R_{t,j}
=
\widetilde{\mathbf R}_{\mathrm{uav},t}
\operatorname{Exp}
\left(
[\Delta_{\mathrm R}\boldsymbol\omega_j]_{\times}
\right),
\boldsymbol\omega_j
\in\{-1,0,1\}^{3},
\end{aligned}
\label{eq:local-attitude-candidates}
\end{equation}
%其中，\(\Delta_{\mathrm R}\) 为角度步长，其余算子定义沿用 A 节。对每个候选姿态，重新计算测量矩阵、增益先验及最大后验增益估计。}
where $\Delta_{\mathrm R}$ is the angular step.
Local rotational perturbations are represented through
the exponential map \cite{brossard2022associating},
with the operators defined in
Section~\ref{Low-Altitude UAV MIMO Channel Representation and Reconstruction}.
For each candidate attitude, the measurement matrix,
gain prior, and MAP gain estimate are recomputed.
%记 \(\breve{\mathbf A}_{t,j}=\breve{\mathbf A}_t(\mathbf R_{t,j})\)、\(\mathbf V_{t,j}=\mathbf V_t(\mathbf R_{t,j})\) 和 \(\mathbf b_{t,j}=\breve{\mathbf A}_{t,j}^{H}\breve{\boldsymbol y}_t\)。将路径复增益边缘化后，忽略与候选姿态无关的常数项，得到边缘负对数似然评分：
Let $\breve{\mathbf A}_{t,j}=\breve{\mathbf A}_t(\mathbf R_{t,j})$, $\mathbf V_{t,j}=\mathbf V_t(\mathbf R_{t,j})$, and $\mathbf b_{t,j}=\breve{\mathbf A}_{t,j}^{H}\breve{\boldsymbol y}_t$. Marginalizing the complex path gains yields the following marginal negative log-likelihood score, up to candidate-independent constants
\vspace{-1mm}
\begin{equation}
\begin{aligned}
e_{t,j}
={}&
\|\breve{\boldsymbol y}_t\|_2^2
-
\operatorname{Re}
\left\{
\mathbf b_{t,j}^{H}
\widehat{\boldsymbol\rho}_t(\mathbf R_{t,j})
\right\}
\\
&+
\log\det
\left(
\mathbf I_{\widehat L_t}
+
\mathbf V_{t,j}^{1/2}
\breve{\mathbf A}_{t,j}^{H}
\breve{\mathbf A}_{t,j}
\mathbf V_{t,j}^{1/2}
\right).
\end{aligned}
\label{eq:attitude-evidence}
\end{equation}
%该评分衡量各候选姿态在增益先验约束下与导频观测的一致性。
This score quantifies the consistency of each candidate attitude with the pilot observation under the gain prior.
To further characterize the pilot-fitting error and the
alignment between the observation and the path responses,
we compute
\vspace{-1mm}
\begin{equation}
\begin{aligned}
r_{t,j}
&=
\left\|
\breve{\boldsymbol y}_t
-
\breve{\mathbf A}_{t,j}
\widehat{\boldsymbol\rho}_t(\mathbf R_{t,j})
\right\|_2^2,\\
c_{t,j}
&=
\mathbf b_{t,j}^{H}
\mathbf V_{t,j}
\mathbf b_{t,j},
\end{aligned}
\label{eq:attitude-pilot-features}
\end{equation}
which represent the pilot-fitting residual and the
prior-weighted response correlation statistic, respectively.
The statistics $e_{t,j}$, $r_{t,j}$, and $c_{t,j}$ are
normalized separately across the  $N_{\mathrm{cand}}$ candidate attitudes.
The normalized statistics are concatenated with the candidate
attitude offsets and observation conditions to form the feature
vector $\boldsymbol f_t$.
%将其与导频拟合残差、先验加权的响应相关性统计量、候选姿态偏移及观测条件共同构成特征向量 \(\boldsymbol f_t\)，并在候选集合内归一化导频相关统计量。
%轻量化网络 \(g_{\boldsymbol\vartheta}(\cdot)\) 根据上述特征预测连续旋转修正量：
A lightweight network $g_{\boldsymbol\vartheta}(\cdot)$ predicts a continuous rotation correction from these features
\vspace{-2mm}
\begin{equation}
\widehat{\boldsymbol\delta}_t
=
2\Delta_{\mathrm R}
\tanh
\left(
g_{\boldsymbol\vartheta}(\boldsymbol f_t)
\right),
\label{eq:attitude-correction-network}
\end{equation}
%其中，\(\boldsymbol\vartheta\) 为网络参数，双曲正切函数逐元素作用。将预测修正量代入 A 节式（20），得到校正姿态 \(\widehat{\mathbf R}_{\mathrm{uav},t}\)。
where $\boldsymbol\vartheta$ denotes the network parameters. 
\color{black}
The network $g_{\boldsymbol\vartheta}(\cdot)$ is a
fully connected multilayer perceptron with two hidden
layers \cite{wang2025toward}, each containing $N_{\mathrm{hid}}$ neurons
with Gaussian
error linear unit activation, and a three-dimensional linear
output layer.
The hyperbolic tangent is applied element-wise to bound
the rotation correction.
Substituting the predicted correction into \eqref{eq:attitude-update} yields the corrected attitude $\widehat{\mathbf R}_{\mathrm{uav},t}$.
During training, the correction target is constructed from the ground-truth attitude as $\boldsymbol\delta_t^\star=[\operatorname{Log}(\widetilde{\mathbf R}_{\mathrm{uav},t}^{T}\mathbf R_{\mathrm{uav},t}^{\mathrm{gt}})]^\vee$, where $\operatorname{Log}(\cdot)$ denotes the matrix logarithm and $(\cdot)^\vee$ is the inverse of the skew-symmetric matrix operator. The network is trained using the component-wise smooth-$L_1$ loss between the normalized corrections $\widehat{\boldsymbol\delta}_t/\Delta_{\mathrm R}$ and $\boldsymbol\delta_t^\star/\Delta_{\mathrm R}$.
\color{black}
During inference, the measurement matrix and gain prior are recomputed at the corrected attitude $\widehat{\mathbf R}_{\mathrm{uav},t}$ to obtain the final path-gain estimate $\widehat{\boldsymbol\rho}_t=\widehat{\boldsymbol\rho}_t(\widehat{\mathbf R}_{\mathrm{uav},t})$. The corrected attitude and final path gains are then substituted into \eqref{eq:full-channel-reconstruction} to recover the full space-frequency domain channel $\widehat{\mathbf H}_t$, completing the channel estimation process of the proposed AA-LMM-CE framework.
\color{black}

\begin{table}[t]
    \centering
    \footnotesize
    \caption{Main Simulation Parameters \cite{kim2026large,kim2026large111,jeong2026large}}
    \label{tab:simulation_params}
    \setlength{\tabcolsep}{3pt}
    \renewcommand{\arraystretch}{1.12}

    \begin{tabular}{
        @{}p{0.43\columnwidth}
        p{\dimexpr0.57\columnwidth-6pt\relax}@{}
    }
        \toprule
        \textbf{Parameter} & \textbf{Value} \\
        \midrule

        BS array configuration
        & $4\times8$ UPA, $N_{\mathrm{bs}}=32$ \\

        UAV array configuration
        & $2\times2$ UPA, $N_{\mathrm{uav}}=4$ \\

        BS position $\mathbf p_{\mathrm{bs}}$
        & $[24,-45,15]^{T}\,\mathrm{m}$ \\

        UAV $x$-coordinate range
        & $[-27,32]\,\mathrm{m}$ \\

        UAV $y$-coordinate range
        & $[-4,4]\,\mathrm{m}$ \\

        UAV altitude range
        & $[40,65]\,\mathrm{m}$ \\

        Carrier frequency $f_c$
        & $28\,\mathrm{GHz}$ \\

        System bandwidth $B$
        & $400\,\mathrm{MHz}$ \\

        Number of pilot OFDM symbols
        & $14$ \\

        Number of pilot resource blocks
        & $64$ \\

        Number of pilot subcarriers $P$
        & $64\times12=768$ \\

        Observation dimension  $N_{\mathrm c}$ & $8$           \\

        Camera model
        & Ideal pinhole RGB-D \\

        Camera configuration
        & $12$ cameras in two rings, $6$ per ring \\

        Azimuth spacing within each ring
        & $60^\circ$ \\

        RGB-D image resolution
        & $320\times320$ pixels \\

        Horizontal/vertical field of view
        & $70^\circ/70^\circ$ \\

                Number of candidate attitudes
        & $27$ \\
        Lightweight MLP hidden layers
        & $2$ \\

        Lightweight MLP width $N_{\mathrm{hid}}$
        & $256$ \\

        \bottomrule
    \end{tabular}
\end{table}

\begin{figure*}[t]
    \centering
    \begin{subfigure}[t]{0.24\textwidth}
        \centering
        \includegraphics[width=\linewidth]{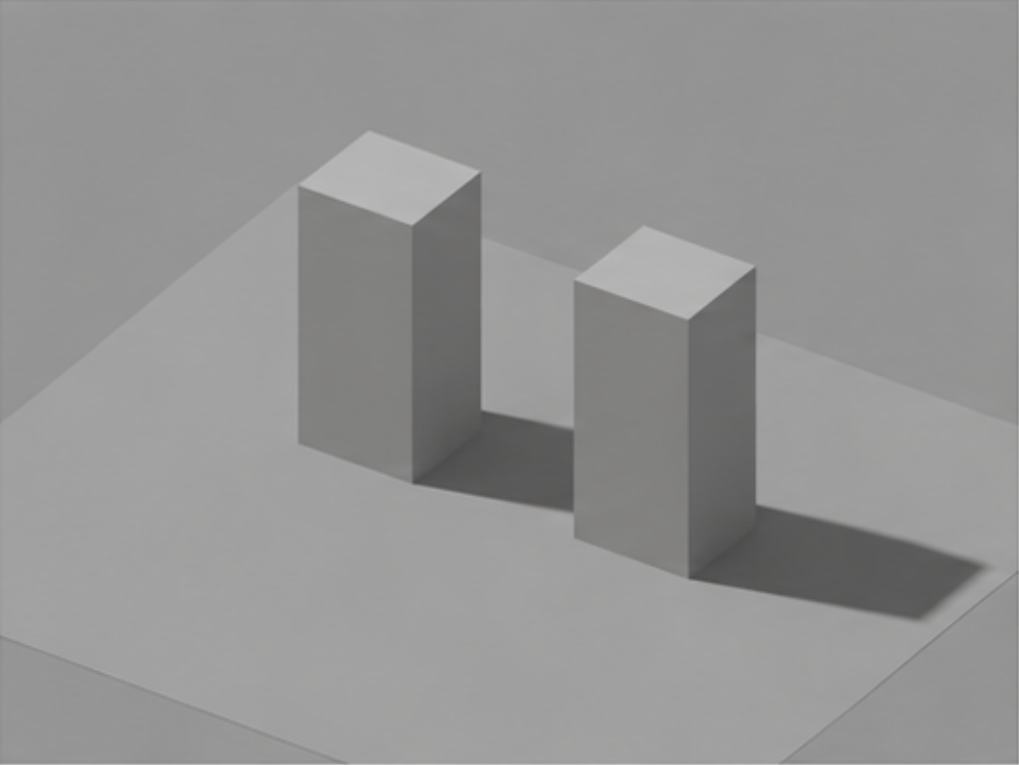}
        \caption{Two-building scenario.}
        \label{fig5a}
    \end{subfigure}\hfill
    \begin{subfigure}[t]{0.24\textwidth}
        \centering
        \includegraphics[width=\linewidth]{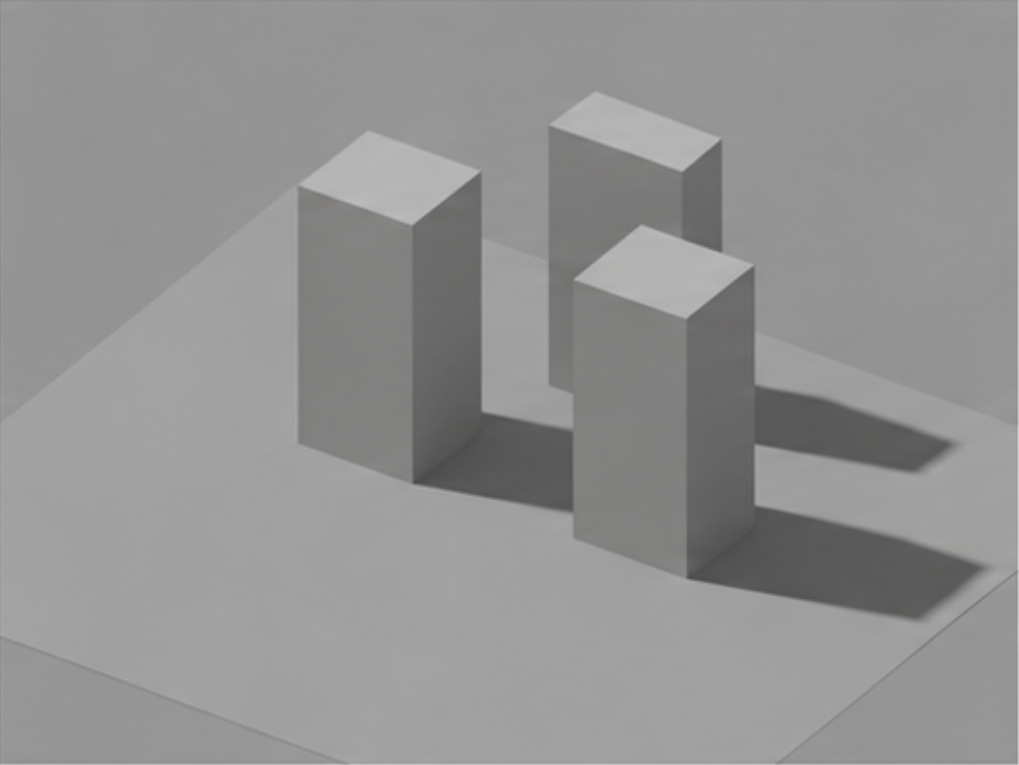}
        \caption{Three-building scenario.}
        \label{fig5b}
    \end{subfigure}\hfill
    \begin{subfigure}[t]{0.24\textwidth}
        \centering
        \includegraphics[width=\linewidth]{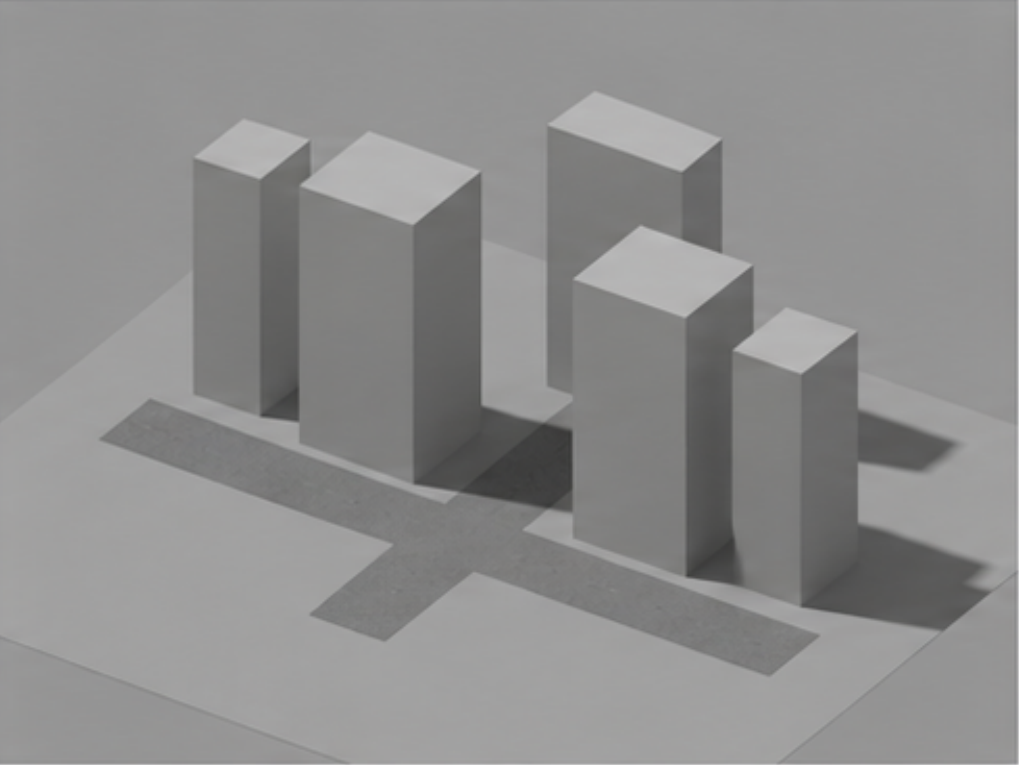}
        \caption{Street-and-multi-building scenario.}
        \label{fig5c}
    \end{subfigure}\hfill
    \begin{subfigure}[t]{0.24\textwidth}
        \centering
        \includegraphics[width=\linewidth]{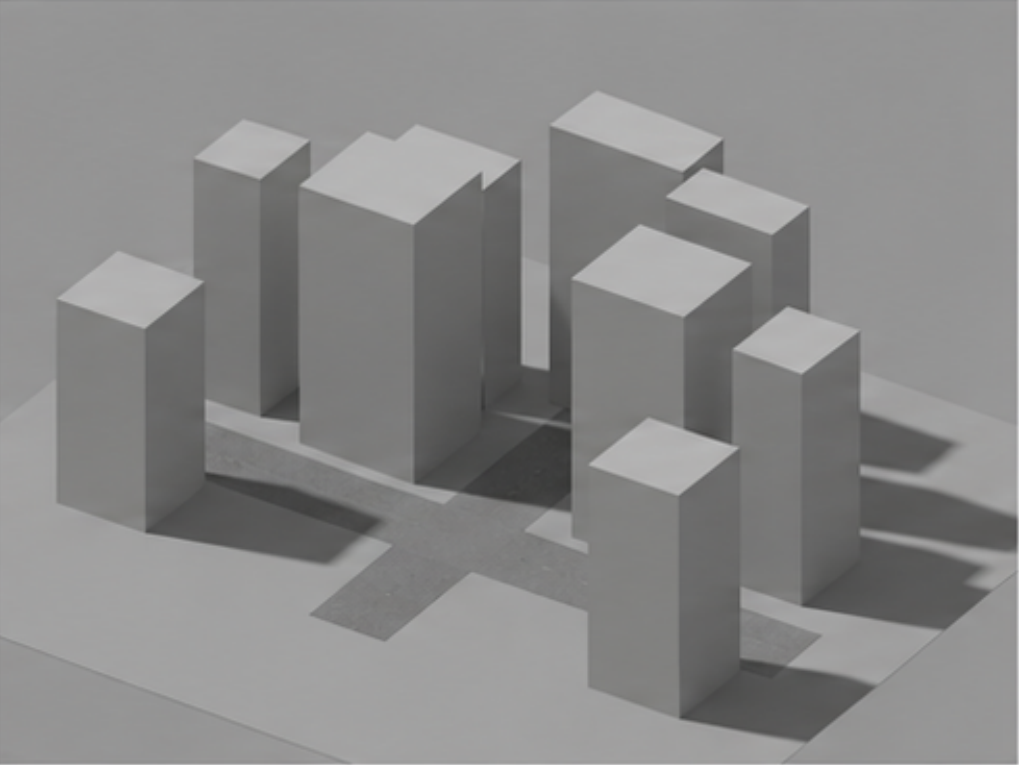}
        \caption{Dense multi-building scenario.}
        \label{fig5d}
    \end{subfigure}

    {\captionsetup{justification=raggedright,singlelinecheck=false}
        \caption{Visualization of four low-altitude propagation environments with increasing structural complexity.}
        \label{fig5}}
\end{figure*}

\vspace{-3mm}

\section{Simulation Results}\label{5}

%本节首先在第 X 节介绍仿真设置与多模态数据集生成方法，随后在第 X 节说明对比基线算法，接着评估所提算法的信道估计性能，最后分析其推理开销与内存占用。
In this section, we first present the simulation setup and multimodal dataset generation in Section~\ref{5-1}, followed by the benchmark algorithms in Section~\ref{5-2}. 
We then evaluate the channel estimation performance of the proposed algorithm in Section~\ref{5-3} and analyze its inference overhead and memory usage in Section~\ref{5-4}.

\vspace{-2mm}

\subsection{Simulation Setup and Multimodal Dataset Generation}
\label{5-1}

We consider a millimeter-wave MIMO-OFDM system for low-altitude UAV communications, with UPAs deployed at both the BS and UAV. The main simulation parameters are summarized in Table~\ref{tab:simulation_params}. The BS position is fixed, whereas UAV positions are sampled from a bounded Gaussian mixture distribution over the specified three-dimensional region. A ray-tracing-based geometric channel model is adopted \cite{kim2026large}. The signal-to-noise ratio (SNR) is varied to evaluate channel estimation performance under different noise levels.

%首先，利用 Blender 构建四种结构复杂度不同的低空传播环境：双建筑基础场景： 仅包含两栋矩形建筑。三建筑基础场景： 仅包含三栋矩形建筑。街道与圆柱散射体场景：三栋矩形建筑以及交叉街道和两栋圆柱形建筑。密集多散射体场景：多栋矩形建筑以及交叉街道和多栋圆柱形建筑。如图 \ref{fig5} 所示。

%随后，利用 NVIDIA Sionna 平台对所生成的环境进行射线追踪，以确定视觉信道参数（VCP），并利用这些参数生成导频测量。此外，通过 Sionna 的渲染功能，使用 RGB-D 相机采集图像，像素分辨率为 $320\times320$，视场角（FoV）为 $\pm27.5^\circ$,如图\ref{}所示。最终，分别生成 \(N_{\mathrm{data}}=8000\)、\(N_{\mathrm{val}}=1000\) 和 \(N_{\mathrm{test}}=1000\) 个样本，用于训练、验证和测试。

We first use the 3D modeling software Blender to construct four low-altitude propagation environments with increasing structural complexity, as shown in Fig.~\ref{fig5}. \textbf{Two-building scenario:} Scene 1 contains two rectangular buildings. \textbf{Three-building scenario:} Scene 2 contains three rectangular buildings. \textbf{Street-and-multi-building scenario:} Scene 3 comprises intersecting streets with multiple rectangular buildings distributed along them. \textbf{Dense multi-building scenario:} Scene 4 features intersecting streets and a denser arrangement of rectangular buildings, resulting in a more complex  layout.

\begin{figure}[t]
	\centering
	\includegraphics[width=\columnwidth]{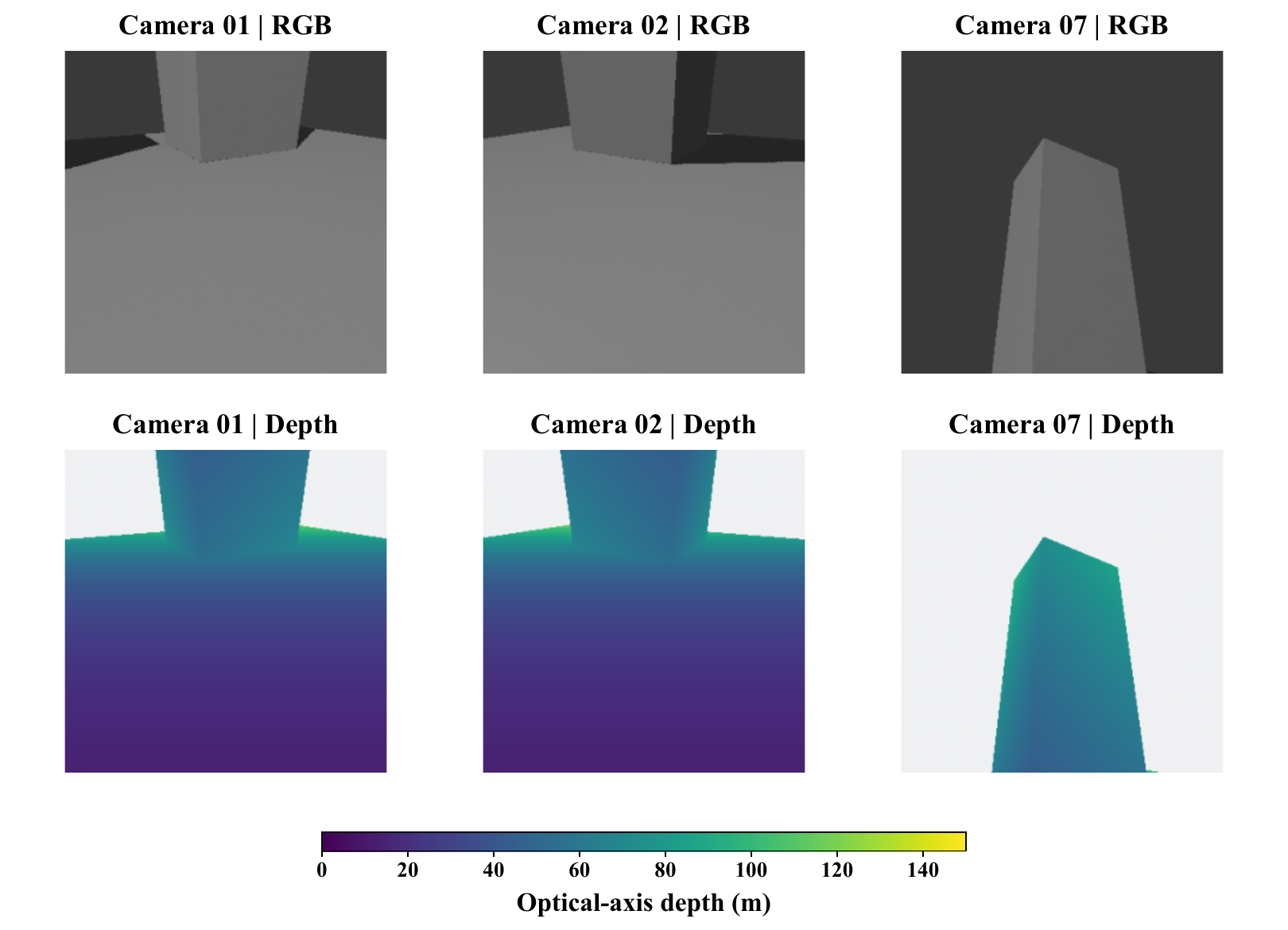}
	%不同相机视角下低空传播环境的 RGB 图像及对应深度图。
\caption{Visualization of RGB images and corresponding depth maps of the low-altitude propagation environment from different camera viewpoints.}
\label{fig:rgbd_observations}
\end{figure}

We then perform ray tracing in each environment using NVIDIA Sionna \cite{kim2026large} to obtain the VCPs, which are subsequently used to generate pilot measurements. In addition, the rendering functionality of Sionna is used to acquire RGB-D images at a resolution of $320\times320$ pixels, as shown in Fig.~\ref{fig:rgbd_observations}. Finally, we generate $N_{\mathrm{data}}=8000$, $N_{\mathrm{val}}=1000$, and $N_{\mathrm{test}}=1000$ samples for training, validation, and testing.
For the proposed AA-LMM-CE framework, we adopt LLaVA-NeXT-Interleave 7B, a pretrained (LMM built on Qwen-1.5-7B-Chat. The model contains seven billion parameters and is designed to process multiple images, videos, and 3D data~\cite{li2024llava}. We fine-tune its attention layers using low-rank adaptation (LoRA) with a rank of $8$. The training objective is the cross-entropy loss between the predicted and ground-truth token probability distributions.

\vspace{-2mm}

\subsection{Benchmarks}\label{5-2}

%本文采用信道预测的归一化均方误差（NMSE）作为性能评价指标，其定义为
%其中，\(\widehat{\mathbf H}(\mathbf p_{\mathrm{UAV}}^{(n)})\) 表示给定 UAV 位置 \(\mathbf p_{\mathrm{UAV}}^{(n)}\) 时的预测信道矩阵。
We evaluate channel estimation performance using the
normalized mean squared error (NMSE) \cite{kim2026large}, defined as
\vspace{-1mm}
\begin{equation}
    \mathrm{NMSE}
    =
    \frac{1}{N_{\mathrm{test}}}
    \sum_{t\in\mathcal T_{\mathrm{test}}}
    \frac{
        \|\mathbf H_t-\widehat{\mathbf H}_t\|_{\mathrm F}^{2}
    }{
        \|\mathbf H_t\|_{\mathrm F}^{2}
    },
    \label{eq:prediction-nmse}
\end{equation}
where $\mathcal T_{\mathrm{test}}$ denotes the test-sample
index set, with $|\mathcal T_{\mathrm{test}}|=N_{\mathrm{test}}$.
 $\mathbf H_t$ and $\widehat{\mathbf H}_t$ are the
ground-truth and estimated downlink channel tensors \cite{zhuang2026dmrs}.
%**线性 GCP 回归：**采用线性模型建立无人机位置到路径角度与传播时延的映射。
%**Transformer–GCP 回归：**利用 Transformer 根据无人机位置直接预测路径角度与传播时延。
%**LMM–GCP 回归：**利用 LMM 融合无人机位置与 RGB-D 观测，直接预测路径角度与传播时延。
%**CNN–VCP 回归：**利用卷积神经网络提取 RGB-D 图像的局部空间特征，结合无人机位置预测反射点坐标，再通过几何关系计算路径角度与传播时延。
%**ViT–VCP 回归：**利用视觉 Transformer 提取 RGB-D 图像的视觉特征，结合无人机位置预测反射点坐标，再通过几何关系计算路径角度与传播时延。
%**不带姿态模块的 LMM–CE：**保留所提框架的 LMM 传播几何学习模块，移除 AA-CR 模块，直接采用含噪 IMU 姿态构建阵列响应，用于评估 AA-CR 模块的整体贡献。
To evaluate the proposed \textbf{AA-LMM-CE} framework, we compare it with the following schemes.
\begin{itemize}
\item \textbf{Linear-based GCP Regression \cite{venugopal2017channel}:}
A linear model directly predicts GCPs, including path angles and propagation delays, from the UAV position.

    \item \textbf{Transformer-based GCP Regression \cite{liu2021swin}:}
    A Transformer directly predicts path angles and propagation delays from the UAV position.

    \item \textbf{LMM-based GCP Regression \cite{kim2026large}:}
    An LMM directly predicts path angles and propagation delays from the input geometric information.

    \item \textbf{CNN-based VCP Regression \cite{kim2026large}:}
    A convolutional neural network (CNN) extracts RGB-D features and combines them with the UAV position to predict reflection points, from which path angles and propagation delays are geometrically derived.

\item \textbf{ViT-based VCP Regression \cite{liu2021swin}:}
A vision Transformer (ViT) extracts RGB-D features and combines them with the UAV position to predict reflection points, from which path angles and propagation delays are derived.

    \item \textbf{Proposed LMM-CE:}
    This scheme retains the proposed LMM-based propagation geometry learning method and removes AA-CR to evaluate its overall contribution.

\end{itemize}

\vspace{-3mm}

\subsection{Performance Comparison}\label{5-3}

\begin{figure}[t]
    \centering
    \includegraphics[width=0.8\columnwidth]{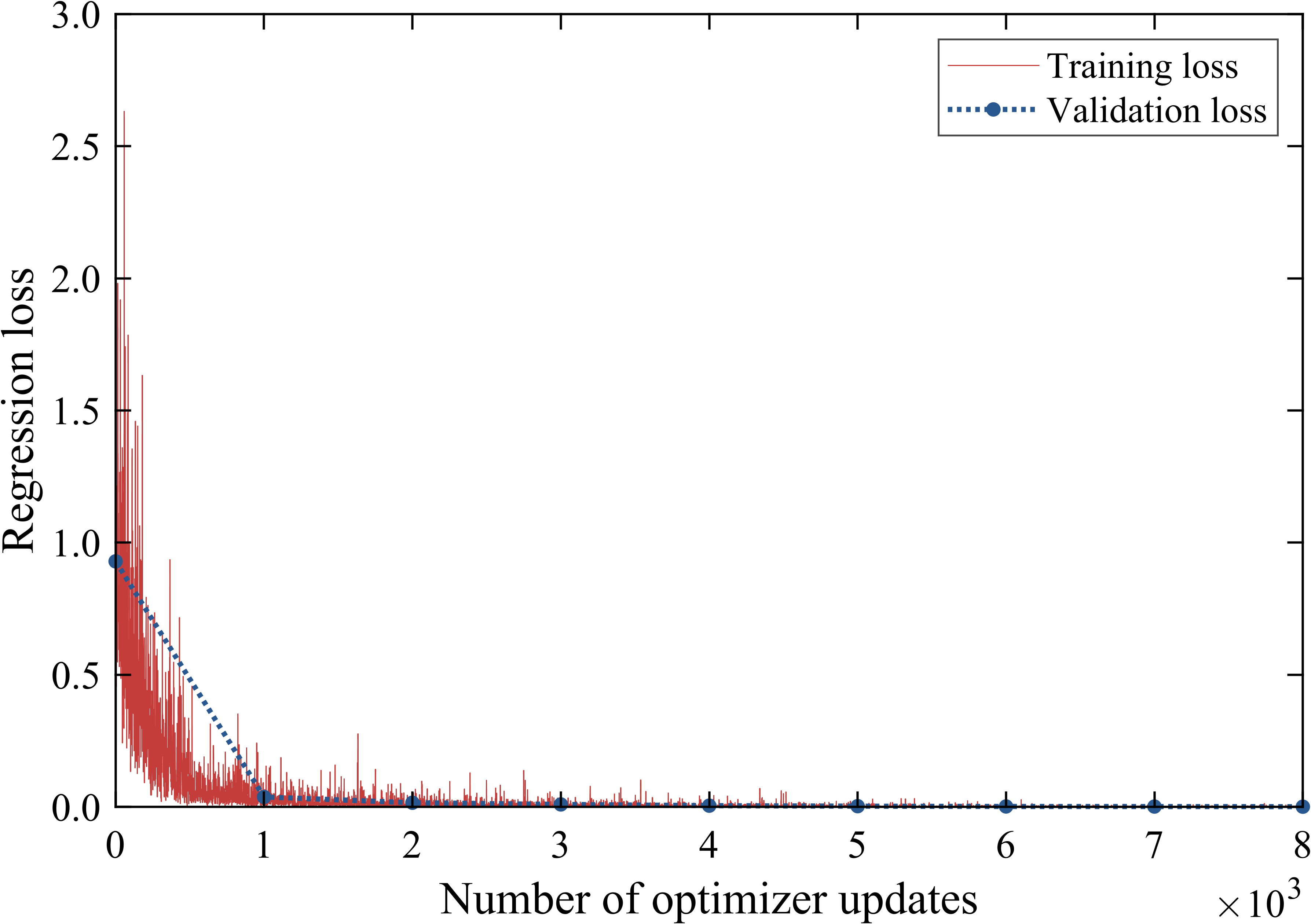}
    \caption{Training and validation regression losses versus the number of optimizer updates during LoRA fine-tuning.}
    \label{fig:refl-training-loss}
\end{figure}

\begin{figure}[t]
    \centering
    \includegraphics[width=0.8\columnwidth]{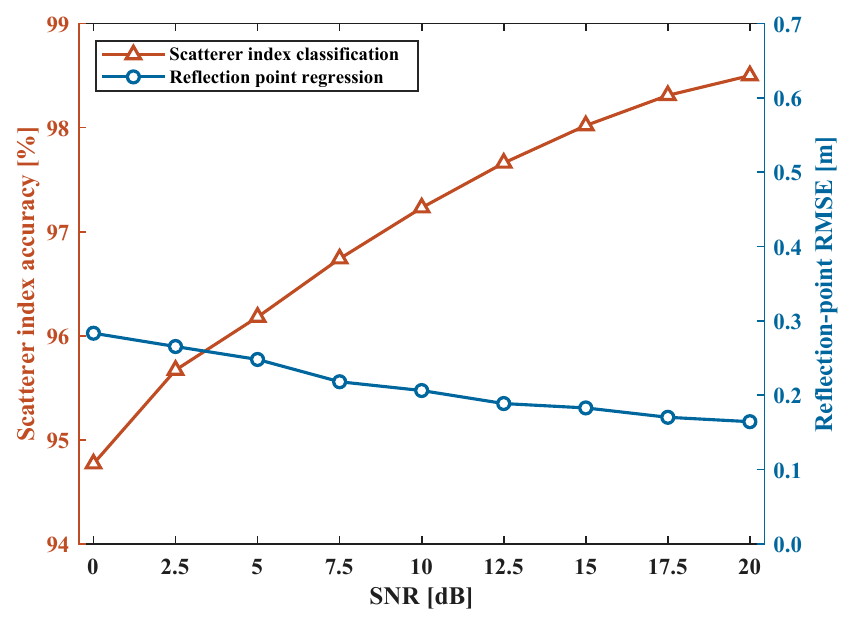}
    \caption{Scatterer index accuracy and reflection-point root mean squared error (RMSE) versus SNR.}
    \label{fig8}
\end{figure}

\begin{figure}[t]
    \centering
    \includegraphics[width=0.85\columnwidth]{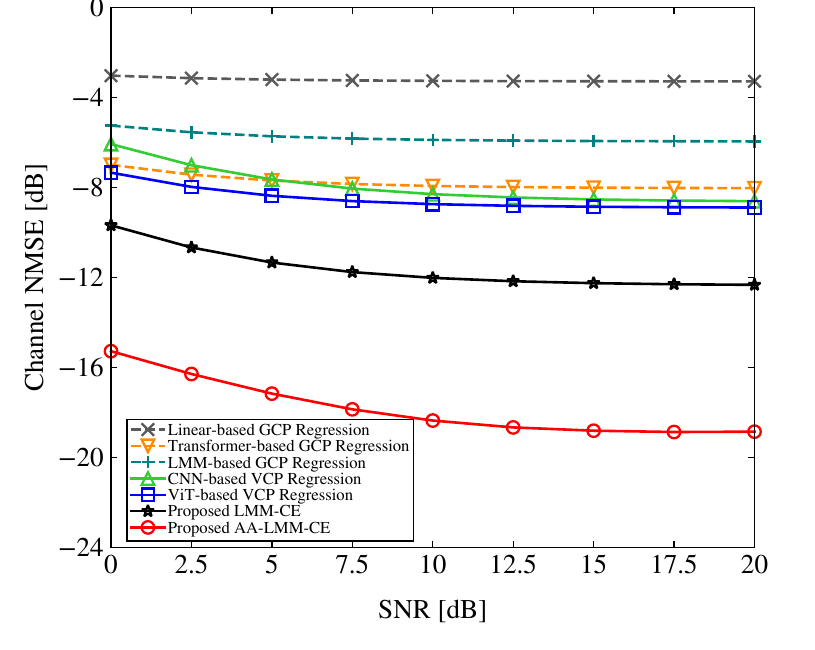}
    \caption{Channel NMSE versus SNR for different schemes in the low-altitude UAV scenario.}
    \label{fig:nmse-online-snr}
\end{figure}

%图 \ref{fig:refl-training-loss} 展示了 LoRA 微调过程中，式 \eqref{eq:refl-total-loss} 所定义的训练与验证回归损失。随着优化器更新次数增加，两种损失均明显下降，表明仅更新少量模型参数即可在训练集与验证集上实现有效收敛。
Fig.~\ref{fig:refl-training-loss} shows the training and validation regression losses defined in \eqref{eq:refl-total-loss} during low-rank adaptation (LoRA) fine-tuning. Both losses decrease substantially as the number of optimizer updates increases, demonstrating effective convergence on the training and validation sets while updating only a small subset of model parameters.
%图 \ref{fig8} 展示了低空 UAV 场景下，所提 AA-LMM-CE 框架的散射体索引准确率与反射点 RMSE 随 SNR 的变化。由于导频观测参与传播几何预测，其 SNR 会影响输入信息的质量，进而影响 VCP 的预测精度。可以观察到，随着 SNR 提高，散射体分类准确率逐步提升，反射点 RMSE 相应降低。即使在较低 SNR 下，所提方法仍保持较好的预测性能，表明其能够结合视觉观测、导频信息与反射约束，推断低空环境中的传播几何。
Fig.~\ref{fig8} shows the scatterer index accuracy and reflection-point RMSE of the proposed AA-LMM-CE framework versus SNR in the low-altitude UAV scenario. Since pilot observations are used for propagation geometry prediction, their SNR affects the quality of the input information and consequently the VCP prediction accuracy. As SNR increases, scatterer classification accuracy improves and reflection-point RMSE decreases. Even at low SNR, the proposed method maintains favorable prediction performance, indicating its ability to combine visual observations, pilot information, and reflection constraints to infer propagation geometry in low-altitude environments.

Fig.~\ref{fig:nmse-online-snr} compares the channel NMSE
of different schemes versus SNR in the considered
low-altitude scenario. Under the same limited pilot
budget, the proposed AA-LMM-CE outperforms all benchmark
schemes across the evaluated SNR range. Both CNN-based and ViT-based
VCP regression outperform Transformer-based GCP regression,
indicating that using VCPs as an intermediate representation
to derive path parameters from environmental geometry
can improve channel estimation accuracy. This observation
also supports the design in
Sections~\ref{subsec:lmm-scatterer-classification}
and~\ref{subsec:lmm-reflection-regression}, which refines
coarse pilot-based estimates through propagation geometry
prediction. Furthermore, at $\mathrm{SNR}=20\,\mathrm{dB}$,
AA-LMM-CE achieves an additional NMSE reduction of
approximately $6.6\,\mathrm{dB}$ over LMM-CE without the
attitude module, corresponding to an approximately
$78\%$ reduction in linear-scale NMSE. This result
demonstrates the effectiveness of the AA-CR module
in Section~\ref{subsec:pilot-assisted-aa-cr}, which
uses pilot-consistency features to guide attitude
correction, mitigating attitude-induced array response
mismatch and improving full channel reconstruction
accuracy.

\begin{figure*}[t]
    \centering
    \begin{subfigure}[t]{0.32\textwidth}
        \centering
            \captionsetup[subfigure]{justification=centering,singlelinecheck=false}
        \includegraphics[width=\linewidth]{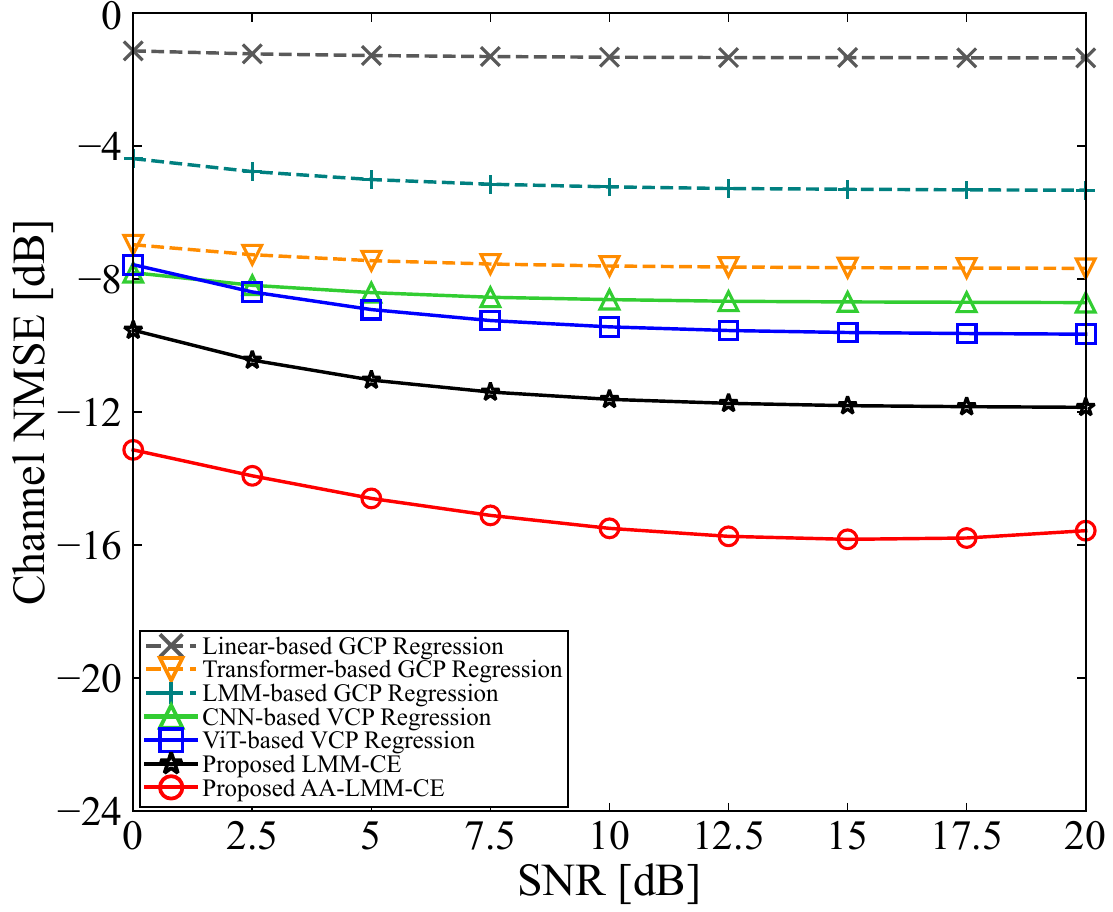}
        \caption{Scene $2$: Three-building scenario.}
        \label{fig:multi-scene-nmse-a}
    \end{subfigure}\hfill
    \begin{subfigure}[t]{0.32\textwidth}
        \centering
        \includegraphics[width=\linewidth]{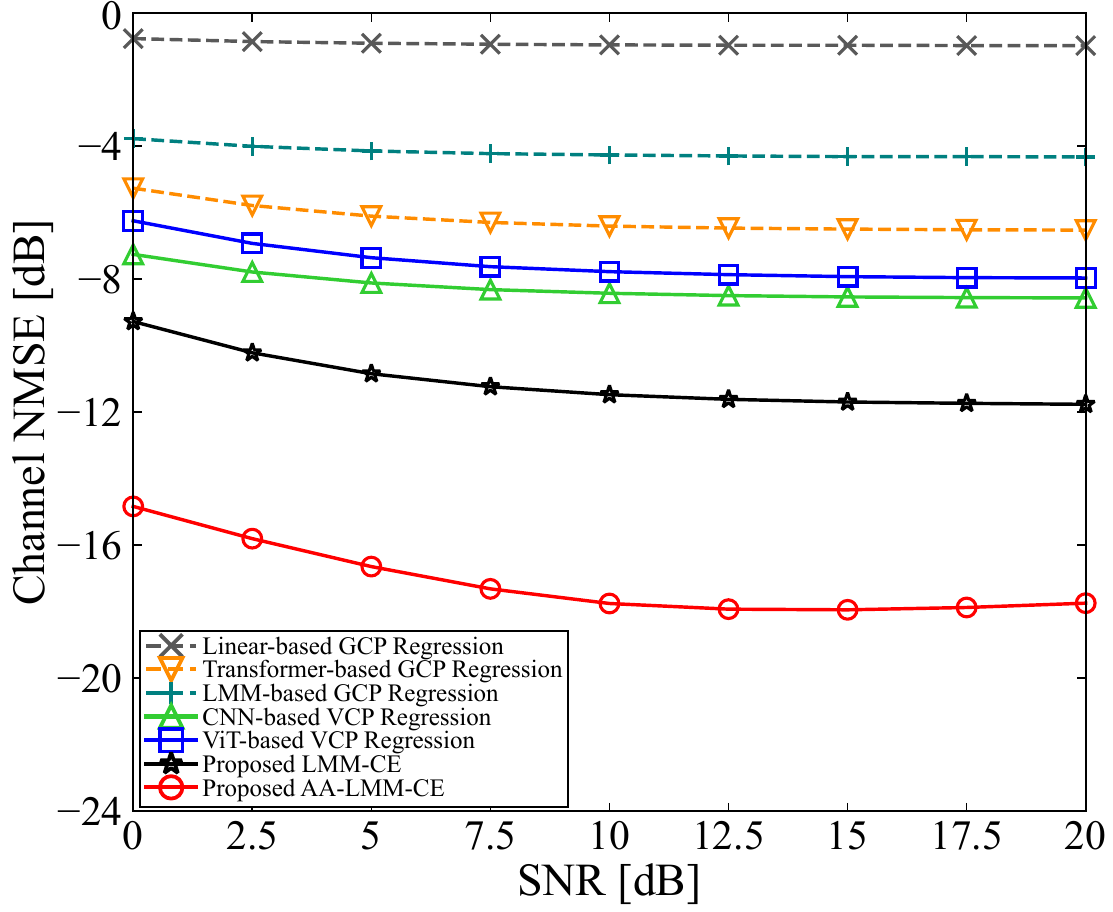}
        \caption{Scene $3$: Street-and-multi-building scenario.}
        \label{fig:multi-scene-nmse-b}
    \end{subfigure}\hfill
    \begin{subfigure}[t]{0.32\textwidth}
        \centering
        \includegraphics[width=\linewidth]{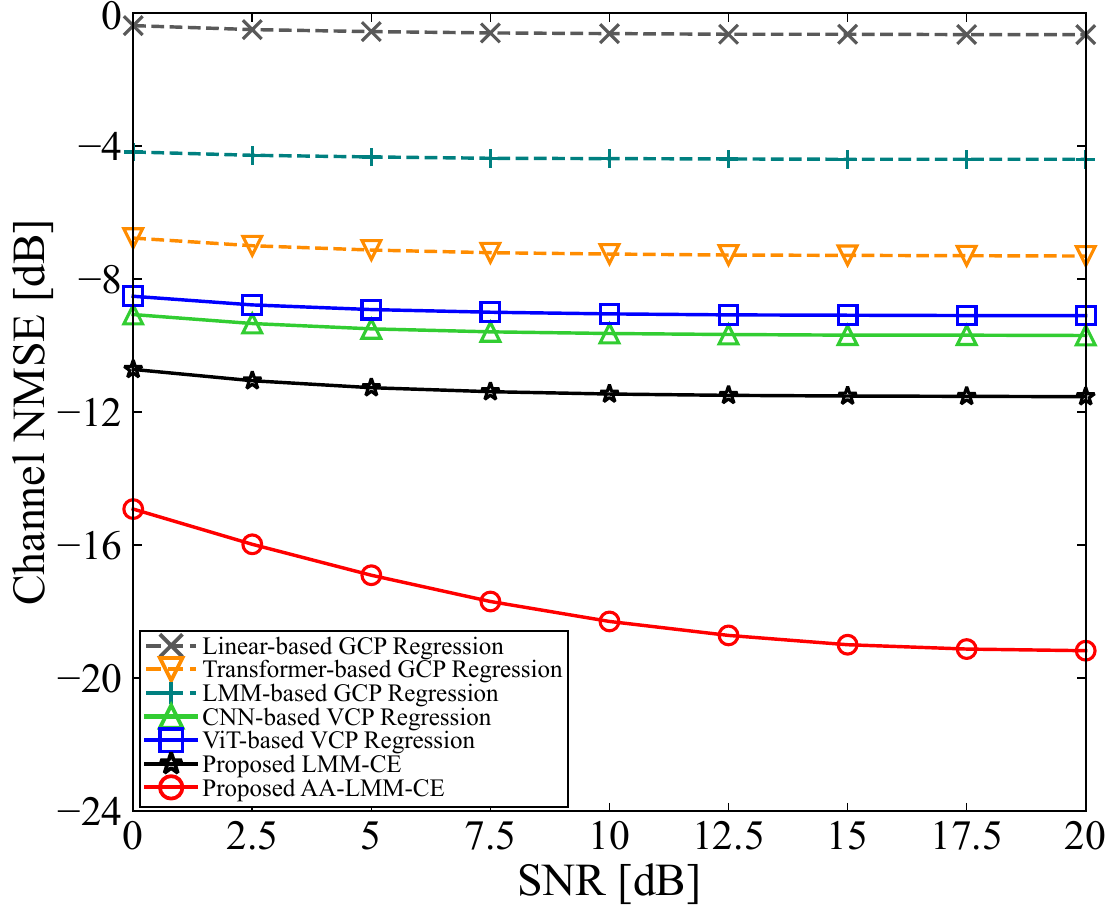}
        \caption{Scene $4$: Dense multi-building scenario.}
        \label{fig:multi-scene-nmse-c}
    \end{subfigure}

    \captionsetup{justification=raggedright,singlelinecheck=false}
    \caption{Channel NMSE versus SNR for different schemes
    in scenes $2$-$4$ shown in Fig.~\ref{fig5}.}
    \label{fig:multi-scene-nmse}
\end{figure*}

\begin{figure*}[t]
    \centering
    \begin{subfigure}[t]{0.32\textwidth}
        \centering
            \captionsetup[subfigure]{justification=centering,singlelinecheck=false}
        \includegraphics[width=\linewidth]{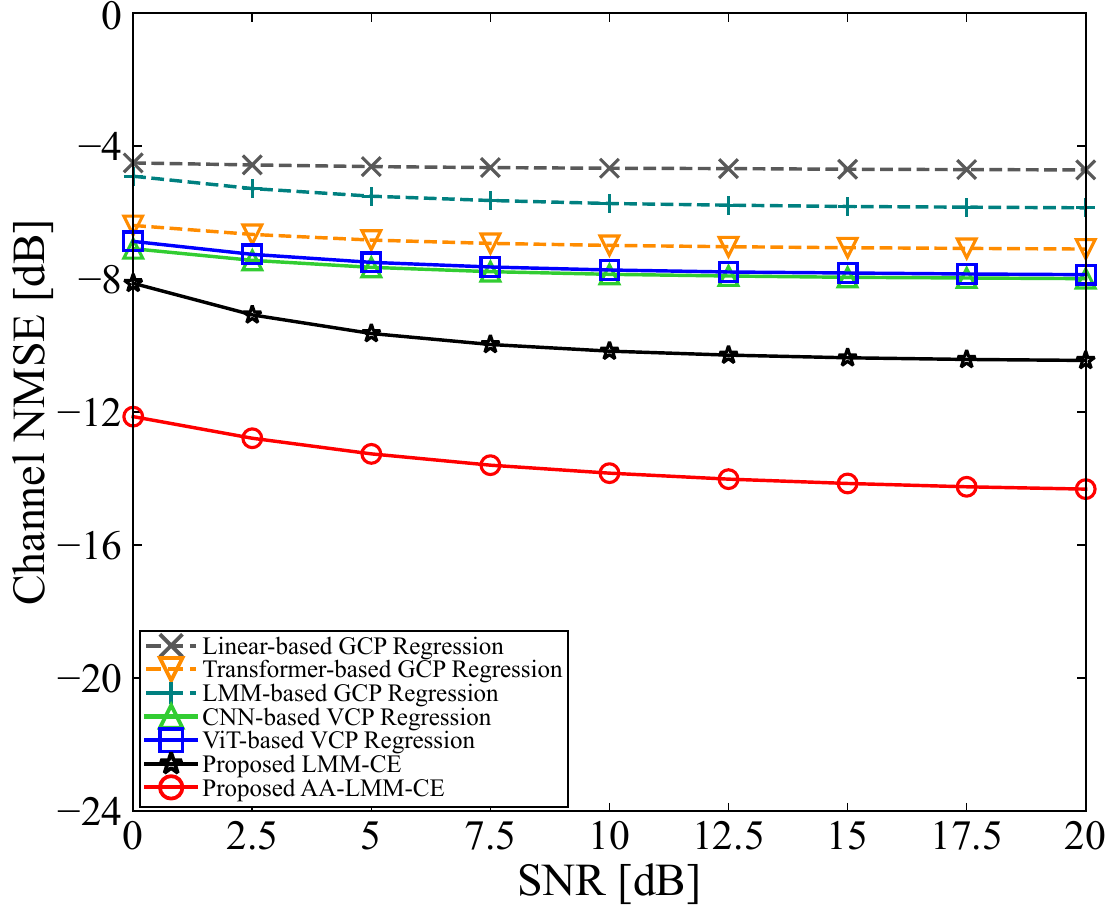}
        \caption{$32$ BS antennas and $8$ UAV antennas.}
        \label{fig:nmse-bs32-uav8}
    \end{subfigure}\hfill
    \begin{subfigure}[t]{0.32\textwidth}
        \centering
        \includegraphics[width=\linewidth]{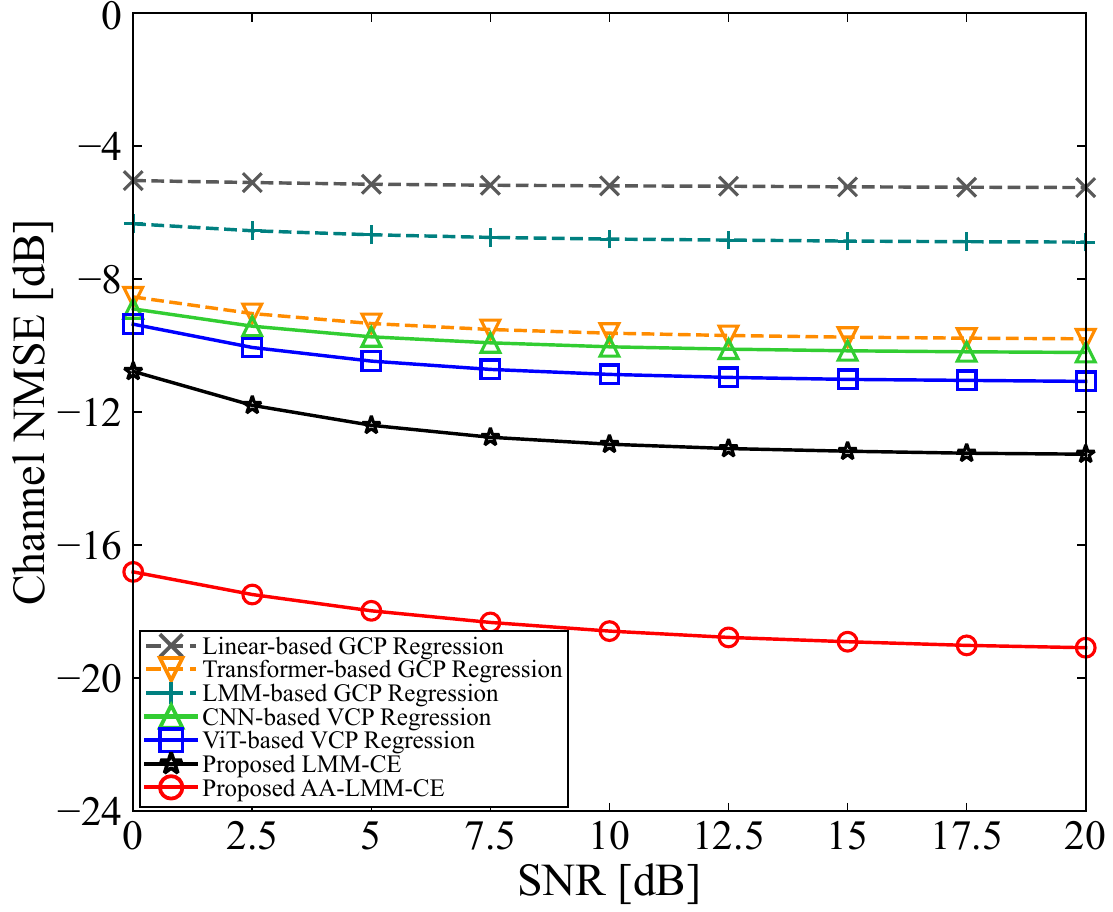}
        \caption{$16$ BS antennas and $4$ UAV antennas.}
        \label{fig:nmse-bs16-uav4}
    \end{subfigure}\hfill
    \begin{subfigure}[t]{0.32\textwidth}
        \centering
        \includegraphics[width=\linewidth]{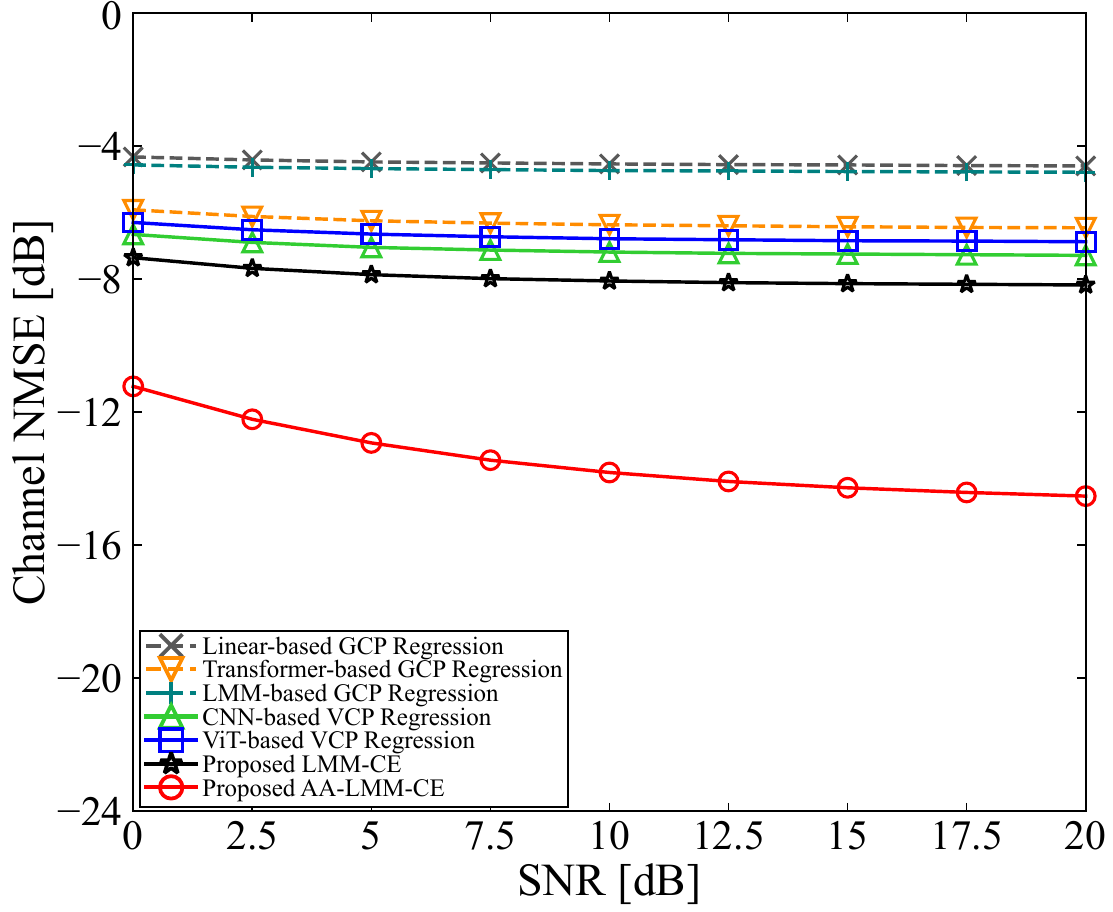}
        \caption{$16$ BS antennas and $8$ UAV antennas.}
        \label{fig:nmse-bs16-uav8}
    \end{subfigure}

    \captionsetup{justification=raggedright,singlelinecheck=false}
    \caption{Channel NMSE versus SNR for different schemes
    under different BS/UAV antenna configurations.}
    \label{fig:nmse-antenna-configurations}
\end{figure*}

Fig.~\ref{fig:multi-scene-nmse} compares the channel NMSE
versus SNR across the four low-altitude scenarios shown
in Fig.~\ref{fig5}. As shown in
Figs.~\ref{fig:nmse-online-snr} and~\ref{fig:multi-scene-nmse},
the proposed LMM-CE outperforms the benchmark schemes
in all four scenarios, while incorporating AA-CR further
improves channel estimation accuracy.
These results
demonstrate that the proposed framework maintains its
performance advantage across different building layouts
and levels of structural complexity. This observation
is consistent with the prompt design in
Sections~\ref{subsec:lmm-scatterer-classification}
and~\ref{subsec:lmm-reflection-regression}: tailoring
environmental descriptions and spatial information
in the prompts to each scenario guides the LMM
to exploit scene-specific geometric cues for identifying
effective reflecting surfaces and predicting reflection
points, providing a geometric basis for channel
reconstruction in different low-altitude environments.

Fig.~\ref{fig:nmse-antenna-configurations} compares the channel NMSE versus SNR of different
schemes under various antenna configurations. In addition
to the default BS/UAV antenna configuration of $32/4$
in Fig.~\ref{fig:nmse-online-snr}, we consider $32/8$,
$16/4$, and $16/8$ configurations. AA-LMM-CE outperforms
all benchmark schemes under these configurations,
demonstrating its adaptability to changes in channel
dimensionality arising from different numbers of transmit
and receive antennas. The framework combines the propagation
geometry predicted in
Sections~\ref{subsec:lmm-scatterer-classification}
and~\ref{subsec:lmm-reflection-regression}
with attitude-dependent array responses for the respective
antenna configurations and estimates complex path gains
from pilot observations, enabling full  channel
reconstruction across different antenna configurations.

\vspace{-2mm}

\subsection{Inference Overhead and Memory Usage}
\label{5-4}

We evaluate the inference time and memory usage of the
proposed algorithm on a local platform equipped with
$6$ NVIDIA GeForce RTX 4090 graphics processing units (GPUs) with $24\,\mathrm{GB}$
of graphics memory each. AA-LMM-CE achieves a channel estimation
NMSE of $-17.62\,\mathrm{dB}$ with an inference time
of $826.51\,\mathrm{ms}$ and a GPU memory usage of
$10{,}894\,\mathrm{MiB}$. In comparison, LMM-CE without
the AA-CR module achieves an NMSE of $-12.04\,\mathrm{dB}$
with comparable inference time and memory usage.
These results demonstrate that AA-CR provides an NMSE
improvement of approximately $5.58\,\mathrm{dB}$ with
modest additional inference and memory overhead,
confirming its effectiveness. Although AA-LMM-CE incurs
non-negligible inference latency and memory overhead,
advances in efficient LMMs and GPU architectures,
together with model compression techniques such as
pruning and quantization, may further reduce its
deployment overhead. Edge learning techniques,
including federated learning and split learning,
may also facilitate deployment in resource-constrained
settings \cite{kim2026large}.

\vspace{-2mm}

\section{Conclusion}
\label{Conclusion}

%本文提出了面向低空 UAV 通信的 AA-LMM-CE 框架，联合利用视觉感知数据、惯性测量单元（IMU）测量与导频观测，获取传播环境的信道上下文信息。通过适配低空三维环境的任务提示，框架利用视觉观测预测散射体索引与反射点，为信道估计提供传播几何依据。进一步，AA-CR 模块利用导频一致性特征校正粗略 IMU 姿态，并结合路径增益先验估计复增益，实现完整频域信道重构。仿真结果表明，所提框架在有限导频条件下优于对比方案，并在所考虑的不同场景与天线配置下保持性能优势。未来将探索该框架在低空通信波束管理与移动性管理中的应用。

In this paper, we proposed the AA-LMM-CE framework for
low-altitude UAV communications, jointly exploiting visual
sensing data, IMU measurements,
and pilot observations to capture contextual channel
information about the propagation environment. Through
task-specific prompts tailored to three-dimensional
low-altitude environments, the framework predicts scatterer
indices and reflection points from visual observations,
providing propagation geometry for channel estimation.
Furthermore, the AA-CR module uses pilot-consistency
features to correct coarse IMU attitude estimates and
incorporates a path-gain prior into complex path gain
estimation, enabling full frequency-domain channel
reconstruction. Simulation results demonstrated that
the proposed framework outperforms the benchmark schemes
under limited pilot resources and maintains its performance
advantage across the considered scenarios and antenna
configurations. Future work will explore its application
to beam management and mobility management in low-altitude
communications.

\color{black}

%\bibliographystyle{IEEEtran}
%\bibliography{Bib/ref}

\bibliographystyle{IEEEtran}
\bibliography{ref261123}

\begin{thebibliography}{10}
\providecommand{\url}[1]{#1}
\csname url@samestyle\endcsname
\providecommand{\newblock}{\relax}
\providecommand{\bibinfo}[2]{#2}
\providecommand{\BIBentrySTDinterwordspacing}{\spaceskip=0pt\relax}
\providecommand{\BIBentryALTinterwordstretchfactor}{4}
\providecommand{\BIBentryALTinterwordspacing}{\spaceskip=\fontdimen2\font plus
\BIBentryALTinterwordstretchfactor\fontdimen3\font minus
  \fontdimen4\font\relax}
\providecommand{\BIBforeignlanguage}[2]{{%
\expandafter\ifx\csname l@#1\endcsname\relax
\typeout{** WARNING: IEEEtran.bst: No hyphenation pattern has been}%
\typeout{** loaded for the language `#1'. Using the pattern for}%
\typeout{** the default language instead.}%
\else
\language=\csname l@#1\endcsname
\fi
#2}}
\providecommand{\BIBdecl}{\relax}
\BIBdecl

\bibitem{wan2026qos}
J.~Wan, K.~He, Y.~Wang, F.~Liu, W.~Wang, and S.~Jin, ``{QoS}-aware hierarchical
  reinforcement learning for joint link selection and trajectory optimization
  in {SAGIN}-supported {UAV} mobility management,'' \emph{IEEE Trans. Mobile
  Comput.}, 2026, early access.

\bibitem{wan2026ckm}
J.~Wan, Y.~Wang, J.~Zhuang, X.~Yi, W.~Wang, and S.~Jin, ``{CKM}-assisted
  reinforcement learning for continuous-action {UAV} trajectory optimization in
  integrated satellite-terrestrial networks,'' \emph{IEEE Trans. Veh.
  Technol.}, 2026, early access.

\bibitem{huang2021empirical}
Z.~Huang, J.~Rodr{\'i}guez-Pi{\~n}eiro, T.~Dom{\'i}nguez-Bola{\~n}o, X.~Cai,
  and X.~Yin, ``Empirical dynamic modeling for low-altitude {UAV} propagation
  channels,'' \emph{IEEE Trans. Wireless Commun.}, vol.~20, no.~8, pp.
  5171--5185, Aug. 2021.

\bibitem{mielke2023application}
D.~M. Mielke, M.~Walter, D.~Becker, M.~A. Bellido-Manganell, and U.-C. Fiebig,
  ``Application of path-based multipath component tracking on air-ground
  channel measurement data,'' \emph{IEEE Trans. Veh. Technol.}, vol.~72, no.~5,
  pp. 5546--5559, May 2023.

\bibitem{Wang2022Jittering}
W.~Wang and W.~Zhang, ``Jittering effects analysis and beam training design for
  {UAV} millimeter wave communications,'' \emph{IEEE Trans. Wireless Commun.},
  vol.~21, no.~5, pp. 3131--3146, May 2022.

\bibitem{zhuang2026dmrs}
J.~Zhuang, H.~Hou, M.~Tang, W.~Wang, S.~Jin, and V.~K.~N. Lau, ``{DMRS}-based
  uplink channel estimation for {MU-MIMO} systems with location-specific {SCSI}
  acquisition,'' \emph{IEEE Trans. Commun.}, vol.~74, pp. 3547--3563, 2026.

\bibitem{zhu2024joint}
Y.~Zhu, J.~Zhuang, G.~Sun, H.~Hou, L.~You, and W.~Wang, ``Joint channel
  estimation and prediction for massive {MIMO} with frequency hopping
  sounding,'' \emph{IEEE Trans. Commun.}, vol.~73, no.~7, pp. 5139--5154, Jul.
  2025.

\bibitem{zhou2025lowoverhead}
B.~Zhou, X.~Yang, S.~Ma, F.~Gao, and G.~Yang, ``Low-overhead channel estimation
  via {3D} extrapolation for {TDD} {mmWave} massive {MIMO} systems under
  high-mobility scenarios,'' \emph{IEEE Trans. Wireless Commun.}, vol.~24,
  no.~4, pp. 2797--2813, Apr. 2025.

\bibitem{venugopal2017channel}
K.~Venugopal, A.~Alkhateeb, N.~Gonz{\'a}lez~Prelcic, and R.~W. Heath, ``Channel
  estimation for hybrid architecture-based wideband millimeter wave systems,''
  \emph{IEEE J. Sel. Areas Commun.}, vol.~35, no.~9, pp. 1996--2009, Sep. 2017.

\bibitem{liao2019closed}
A.~Liao, Z.~Gao, H.~Wang, S.~Chen, M.-S. Alouini, and H.~Yin, ``Closed-loop
  sparse channel estimation for wideband millimeter-wave full-dimensional
  {MIMO} systems,'' \emph{IEEE Trans. Commun.}, vol.~67, no.~12, pp.
  8329--8345, Dec. 2019.

\bibitem{bai2022nonstationary}
L.~Bai, Z.~Huang, and X.~Cheng, ``A non-stationary {6G} {UAV} channel model
  with {3D} continuously arbitrary trajectory and self-rotation,'' \emph{IEEE
  Trans. Wireless Commun.}, vol.~21, no.~12, pp. 10\,592--10\,606, Dec. 2022.

\bibitem{zeng2024tutorial}
Y.~Zeng, J.~Chen, J.~Xu, D.~Wu, X.~Xu, S.~Jin, X.~Gao, D.~Gesbert, S.~Cui, and
  R.~Zhang, ``A tutorial on environment-aware communications via channel
  knowledge map for {6G},'' \emph{IEEE Commun. Surveys Tuts.}, vol.~26, no.~3,
  pp. 1478--1519, 2024.

\bibitem{wu2024environment}
D.~Wu, Y.~Qiu, Y.~Zeng, and F.~Wen, ``Environment-aware channel estimation via
  integrating channel knowledge map and dynamic sensing information,''
  \emph{IEEE Wireless Commun. Lett.}, vol.~13, no.~12, pp. 3608--3612, Dec.
  2024.

\bibitem{wan2026scheduling}
J.~Wan, H.~Hou, J.~Zhuang, W.~Wang, and S.~Jin, ``A channel knowledge
  map-driven two-stage coordinated user scheduling in multi-cell massive {MIMO}
  systems,'' \emph{IEEE Trans. Commun.}, vol.~74, pp. 12\,544--12\,560, 2026.

\bibitem{wan2026toward}
J.~Wan, Y.~Wang, J.~Zhuang, W.~Wang, and T.~Q.~S. Quek, ``Toward secure
  communications for a {UAV} swarm with movable antennas in {SAGIN}:
  {CKM}-enabled multi-agent reinforcement learning framework,'' \emph{arXiv
  preprint arXiv:2608.27973}, Aug. 2026.

\bibitem{ding2022digital}
C.~Ding and I.~W.-H. Ho, ``Digital-twin-enabled city-model-aware deep learning
  for dynamic channel estimation in urban vehicular environments,'' \emph{IEEE
  Trans. Green Commun. Netw.}, vol.~6, no.~3, pp. 1604--1612, Sep. 2022.

\bibitem{khan2022digital}
L.~U. Khan, Z.~Han, W.~Saad, E.~Hossain, M.~Guizani, and C.~S. Hong, ``Digital
  twin of wireless systems: Overview, taxonomy, challenges, and
  opportunities,'' \emph{IEEE Commun. Surveys Tuts.}, vol.~24, no.~4, pp.
  2230--2254, 2022.

\bibitem{zhuang2026olam}
J.~Zhuang, Y.~Wang, H.~Hou, Y.~Han, W.~Wang, S.~Jin, J.~Wang, and B.~Ottersten,
  ``Extract the best, discard the rest: {CSI} feedback with offline large {AI}
  models,'' \emph{IEEE Trans. Commun.}, vol.~74, pp. 14\,277--14\,293, 2026.

\bibitem{cui2024survey}
C.~Cui, Y.~Ma, X.~Cao, W.~Ye, Y.~Zhou, K.~Liang, J.~Chen, J.~Lu, Z.~Yang, K.-D.
  Liao, T.~Gao, E.~Li, K.~Tang, Z.~Cao, T.~Zhou, A.~Liu, X.~Yan, S.~Mei,
  J.~Cao, Z.~Wang, and C.~Zheng, ``A survey on multimodal large language models
  for autonomous driving,'' in \emph{Proc. {IEEE/CVF} Winter Conf. Appl.
  Comput. Vis. Workshops ({WACVW})}, Jan. 2024, pp. 958--979.

\bibitem{kim2026large111}
S.~Kim, S.~Saha, S.~Jeong, B.~Shim, and M.~Z. Win, ``Large multimodal
  model-based environment-aware beam management,'' \emph{IEEE J. Sel. Areas
  Commun.}, vol.~44, pp. 991--1007, 2026.

\bibitem{kim2026large}
S.~Kim, S.~Jeong, J.~Wu, B.~Shim, and M.~Z. Win, ``Large multimodal model-based
  environment-aware channel estimation,'' \emph{IEEE J. Sel. Areas Commun.},
  vol.~43, no.~12, pp. 4059--4075, Dec. 2025.

\bibitem{jeong2026large}
S.~Jeong, S.~Shin, S.~Kim, J.~Wu, and B.~Shim, ``Large multimodal model-based
  environment-aware mobility management,'' \emph{IEEE Trans. Wireless Commun.},
  vol.~25, pp. 20\,132--20\,149, 2026.

\bibitem{wang2026statistical}
Y.~Wang, V.~N. Ha, K.~Ntontin, H.~Yan, W.~Wang, S.~Chatzinotas, and
  B.~Ottersten, ``Statistical {CSI}-based distributed precoding design for
  {OFDM}-cooperative multi-satellite systems,'' \emph{IEEE J. Sel. Areas
  Commun.}, 2026.

\bibitem{wang2026multi}
Y.~Wang, Y.~Zhu, V.~N. Ha, W.~Wang, R.~Ding, S.~Chatzinotas, and B.~Ottersten,
  ``Multi-satellite multi-stream beamspace massive {MIMO} transmission,''
  \emph{IEEE Trans. Commun.}, 2026.

\bibitem{furgale2013unified}
P.~Furgale, J.~Rehder, and R.~Siegwart, ``Unified temporal and spatial
  calibration for multi-sensor systems,'' in \emph{Proc. IEEE/RSJ Int. Conf.
  Intell. Robots Syst. (IROS)}, 2013, pp. 1280--1286.

\bibitem{poddar2024tutorial}
H.~Poddar, S.~Ju, D.~Shakya, and T.~S. Rappaport, ``A tutorial on {NYUSIM}:
  Sub-terahertz and millimeter-wave channel simulator for {5G}, {6G}, and
  beyond,'' \emph{IEEE Commun. Surveys Tuts.}, vol.~26, no.~2, pp. 824--857,
  2024.

\bibitem{wang2018spatial}
B.~Wang, F.~Gao, S.~Jin, H.~Lin, and G.~Y. Li, ``Spatial- and
  frequency-wideband effects in millimeter-wave massive {MIMO} systems,''
  \emph{IEEE Trans. Signal Process.}, vol.~66, no.~13, pp. 3393--3406, Jul.
  2018.

\bibitem{han2015multiray}
C.~Han, A.~O. Bicen, and I.~F. Akyildiz, ``Multi-ray channel modeling and
  wideband characterization for wireless communications in the terahertz
  band,'' \emph{IEEE Trans. Wireless Commun.}, vol.~14, no.~5, pp. 2402--2412,
  May 2015.

\bibitem{liu2023visual}
H.~Liu, C.~Li, Q.~Wu, and Y.~J. Lee, ``Visual instruction tuning,'' in
  \emph{Advances in Neural Information Processing Systems}, vol.~36, 2023, pp.
  34\,892--34\,916.

\bibitem{prasanna2021mmwave}
D.~Prasanna and C.~R. Murthy, ``{mmWave} channel estimation via compressive
  covariance estimation: Role of sparsity and intra-vector correlation,''
  \emph{IEEE Trans. Signal Process.}, vol.~69, pp. 2356--2370, 2021.

\bibitem{brossard2022associating}
M.~Brossard, A.~Barrau, P.~Chauchat, and S.~Bonnabel, ``Associating uncertainty
  to extended poses for on {Lie} group {IMU} preintegration with rotating
  {Earth},'' \emph{IEEE Trans. Robot.}, vol.~38, no.~2, pp. 998--1015, Apr.
  2022.

\bibitem{wang2025toward}
Y.~Wang, H.~Hou, X.~Yi, W.~Wang, and S.~Jin, ``Toward unified {AI} models for
  {MU-MIMO} communications: A tensor equivariance framework,'' \emph{IEEE
  Trans. Wireless Commun.}, vol.~24, no.~12, pp. 10\,517--10\,533, Dec. 2025.

\bibitem{li2024llava}
F.~Li, R.~Zhang, H.~Zhang, Y.~Zhang, B.~Li, W.~Li, Z.~Ma, and C.~Li,
  ``Llava-next-interleave: Tackling multi-image, video, and 3d in large
  multimodal models,'' \emph{arXiv preprint arXiv:2407.07895}, 2024.

\bibitem{liu2021swin}
Z.~Liu, Y.~Lin, Y.~Cao, H.~Hu, Y.~Wei, Z.~Zhang, S.~Lin, and B.~Guo, ``{Swin
  Transformer}: Hierarchical vision transformer using shifted windows,'' in
  \emph{Proc. {IEEE/CVF} Int. Conf. Comput. Vis. ({ICCV})}, Oct. 2021, pp.
  9992--10\,002.

\end{thebibliography}

	\end{document}